\documentclass[12pt,english]{article}
\usepackage[T1]{fontenc}
\usepackage[utf8]{inputenc}
\usepackage{amsmath}
\usepackage{amsthm}
\usepackage{amssymb}
\usepackage{geometry}
\usepackage{setspace}
\usepackage[authoryear]{natbib}
\makeatletter
\theoremstyle{definition}
\newtheorem{defn}{\protect\definitionname}
\theoremstyle{plain}
\newtheorem{prop}{\protect\propositionname}
\theoremstyle{plain}
\newtheorem{lem}{\protect\lemmaname}
\theoremstyle{plain}
\newtheorem{thm}{\protect\theoremname}
\theoremstyle{plain}
\newtheorem{cor}{\protect\corollaryname}

\@ifundefined{date}{}{\date{}}

\usepackage{nicefrac}
\usepackage{setspace}
\usepackage{chngcntr}
\usepackage{microtype}
\usepackage{needspace}
\usepackage{lmodern}
\usepackage{tikz}
\usepackage{tkz-tab}
\usepackage{caption}
\usepackage{subcaption}
\usepackage{graphicx}

\usepackage{abstract}

\usepackage{parskip}

\title{Data-Driven Multidimensional Screening}
\usepackage{amsmath,amsthm,amssymb,amsfonts} 

\author{Maxwell Rosenthal\thanks{Georgia Institute of Technology.  Email: \href{mailto:rosenthal@gatech.edu}{rosenthal@gatech.edu}.  I used ChatGPT and Claude throughout the research process.}}

\date{\today}

\def\D{\;\mathrm{d}}

\usepackage[colorlinks=true,linkcolor=blue,citecolor=blue,urlcolor=blue,hyperfootnotes=false,hypertexnames=false]{hyperref}
\hypersetup{pdftitle={Data-Driven Multidimensional Screening},pdfauthor={Maxwell Rosenthal},pdfkeywords={multidimensional screening, robust mechanism design, revealed preference}}
\makeatother

\usepackage{babel}
\providecommand{\corollaryname}{Corollary}
\providecommand{\definitionname}{Definition}
\providecommand{\lemmaname}{Lemma}
\providecommand{\propositionname}{Proposition}
\providecommand{\theoremname}{Theorem}

\begin{document}
\maketitle
\begin{abstract}
\setstretch{1.0}This paper introduces a data-driven multidimensional
screening problem in which the agent has unknown and transient information
about his valuations. Allocations have $d\geq1$ independent components,
the agent's utility is linear in his allocation, and the principal's
costs are strictly convex but not necessarily additively separable.
The principal observes data on the distribution of choices made by
a population of decision makers from each of finitely many exogenously
specified menus under unknown information structures that may vary
across menus. The agent's tastes are representative of the population,
his information may differ from theirs, and the principal views any
distribution of valuations that rationalizes the data as possible.
She evaluates mechanisms according to their worst-case expected payoff
against the set of all such type distributions and all information
structures for the agent.

In all cases, there exists a robustly optimal \textit{vertical mechanism}
that sells a single bundle in variable quantities. Every optimal mechanism
contains this vertical mechanism. We determine the composition of
the optimal bundle and the price of each quantity, characterize all
optimal mechanisms, and provide necessary and sufficient conditions
under which the separate selling mechanism obtained by debundling
our vertical mechanism is itself optimal. Finally, we characterize
when additional data are strictly valuable to the principal.
\end{abstract}


\section{\label{sec: introduction}Motivating example}

A Seller (principal) hires an analyst to design and price bundles
of goods to be sold to a Buyer (agent). In turn, the analyst asks
the Seller for information about the Buyer's tastes. The Seller knows
that the Buyer's payoff is linear in the quantities of the goods he
is allocated and quasilinear in his payment for those goods. The Seller
knows neither how the Buyer's valuations for the goods are distributed
nor what information he possesses about those valuations. Instead,
she supplies the analyst with a record of the bundles she has marketed
to a continuum of Consumers (decision makers), their prices, and the
fraction of Consumers who purchased each. The Buyer's valuations are
representative of the Consumers', but his information about his valuations
potentially differs from theirs. Regardless of whether or not the
analyst has subjective beliefs about the Buyer's preferences, the
Seller demands an objective analysis and views any distribution of
valuations consistent with the data as plausible. Which bundles should
the Seller offer and what prices should she charge for them if she
wishes to maximize guaranteed expected profit given her residual uncertainty
about the Buyer's valuations and her ignorance of his information?

For the purposes of illustration, suppose there are two goods and
the Seller's cost of producing quantities $(q_{1},q_{2})$ is $(q_{1}^{2}+q_{2}^{2})/2$.
The data record that when offered a choice between the bundle $(1,1)$
at price $8$ and the outside option $(0,0)$ at price $0$, half
the Consumers choose the former and half choose the latter. Regardless
of their information at the time of purchase, the expected value of
the bundle to the participating Consumers must match or exceed the
recorded price. In turn, because all Consumers regard goods as freely
disposable, the population-wide expected value of the bundle is no
less than $(1/2)\times8=4$. To see that this lower bound is tight,
consider a population in which half the Consumers value the bundle
at eight, half value it at zero, and every Consumer knows his valuation
exactly. On the one hand, that distribution of valuations rationalizes
the data. On the other hand, if that distribution is the true distribution
and the Buyer receives no information about his valuation, then his
expected valuation is $4$ and he declines to participate if the Seller
repeats the offer in the data. Can she do better?

Despite its poor guarantee, there are virtues to the mechanism that
repeats the historical offer. In particular, while the data are informative
about how Consumers value receiving one unit of each good, they are
silent about the division of that value across the two goods. Because
the tight lower bound on the population expected value for any bundle
is four times the smaller of its two components, reducing the quantity
of the more abundant good to that of the less abundant good reduces
the Seller's costs without lowering this bound. From that point of
view, the failure of the historical mechanism lies not in its use
of proportionate allocations but in its inflexibility. 

To confirm that intuition, let the Buyer's posterior expected gross
utility from bundle $(q,q)$ be $vq$ and consider the mechanism that
offers every such bundle with $q\geq0$ at a markup of $aq$ over
the Seller's cost $q^{2}$ for $a\geq0$. The Buyer's first-order
condition implies that, conditional on participation, his preferred
quantity is $(v-a)/2$ and the Seller's payoff $a(v-a)/2$ is affine
in his posterior mean valuation $v$ of the unit bundle $(1,1)$.
In turn, Jensen's inequality and our tight bound on the expectation
of $v$ imply that the Seller's guarantee is the greater of zero and
$a(4-a)/2$. Direct calculation yields optimal per-unit markup $a^{*}=2$
and guarantee $2$. As we show in Section \ref{subsec: optimal mechanism solution},
this mechanism is optimal among all mechanisms. More generally, there
always exists an optimal mechanism that offers a single bundle in
variable quantities, although that bundle need not be proportional
to any bundle in the data. We return to this example at several points
in the paper.

\section{Overview}

This paper introduces a data-driven multidimensional screening problem
in which the agent has unknown and transient information about his
nonnegative valuations $\theta$. The agent's payoff from allocation
$q$ at price $t$ is $\sum\theta_{i}q_{i}-t$ and the principal's
payoff is $t-c(q)$, where the cost function $c$ is strictly convex
but not necessarily additively separable. The principal observes data
on the fully supported\footnote{Our full support assumption significantly suppresses technicalities
without changing the form of our optimal mechanism or our primary
qualitative conclusions. We relax it in Section \ref{sec:relax}.} distribution of choices made by a population of decision makers from
each of finitely many exogenously specified menus of priced allocations.
Each menu is nonempty, finite, and may or may not contain the outside
option. The same population chooses from each menu, but the principal
does not observe the joint distribution of choices across menus. While
the agent is a representative member of this population, his information
may differ from theirs and theirs may differ across menus. We allow
for but do not require finite-sample uncertainty about the true population
choice distributions, and assume only that the principal's confidence
set is compact, convex, nonempty, and consistent with the aforementioned
full support assumption.

Our results are as follows. First, by the linearity of the agent's
preferences, his ranking of the alternatives in any given mechanism
depends on his information only through his posterior mean valuations.
We show in Proposition~\ref{Prop: M to G} that the choice data impose
only first-moment restrictions on the distribution of these posterior
means. In the motivating example, we argued that the Buyer's posterior
expected valuation $v$ of the bundle $(1,1)$ has mean at least $4$.
Conversely, the data are consistent with any distribution of $v$
on the nonnegative real line with finite mean at least $4$.

Second, we use this characterization to reduce the principal's problem
to a robust multidimensional screening problem with moment restrictions
derived from data. For each bundle of goods, we construct in closed
form (i) a \emph{vertical mechanism} that sells the bundle in variable
quantities according to a nonlinear price schedule and (ii) a corresponding
candidate adversarial distribution of the agent's posterior mean valuations.
In Theorem \ref{Theorem: optimal mechanism}, we characterize the
optimal bundle as the unique solution to an explicit finite-dimensional
strictly concave maximization problem and show that the corresponding
vertical mechanism and adversarial distribution form a saddle point
of the principal's problem. As in the motivating example, under each
of these mechanisms the principal's payoff conditional on participation
is affine in the agent's posterior mean valuation of the bundle. For
any given distribution of valuations, the principal's expected payoff
is therefore independent of what the agent learns about his valuations
so long as he participates with probability one. This alignment-driven
optimality result is analogous to those that appear in other areas
of robust mechanism design \citep{Carroll2015}.

\begingroup\widowpenalty=10000\relax{}Third, we characterize all
optimal mechanisms. By Theorem~\ref{Theorem: optimal mechanism},
every optimal mechanism contains the optimal vertical mechanism. We
show in Theorem~\ref{thm: all optimal mechanisms} that additions
to the vertical mechanism preserve optimality if and only if the principal's
profit under the enlarged menu meets an explicit affine lower bound
at every posterior mean. For each bundle the vertical mechanism does
not offer, we determine the lowest price at which any optimal mechanism
offers it (Corollary~\ref{cor: prices for all bundles}). While adding
a single such bundle at its lowest price need not preserve optimality,
adding all of them at their respective lowest prices does. \par\endgroup

We consider three extensions. First, we identify a necessary and sufficient
condition on the principal's costs for separate selling to be optimal
(Proposition~\ref{prop: separate}). Whenever this condition holds,
debundling the optimal vertical mechanism yields an optimal separate
selling mechanism. In Proposition \ref{prop: separate increasing differences},
we show that pairwise increasing differences in the principal's costs
are sufficient for separate selling to be optimal under every dataset.
This includes the additively separable case with any number of goods,
as in \citet{Carroll2017}. Second, we consider an exercise in which
the principal receives additional data on the fraction of decision
makers who purchased a particular bundle when offered it alone. In
that context, we show that whenever the additional data strictly raise
the profit guarantee, the new optimal bundle must include every good
in the observed offer. Third, and finally, we relax the full support
assumption. The optimal bundle may change discontinuously as a choice
share falls to zero. Even then, every optimal mechanism contains the
vertical mechanism, and the same condition on costs characterizes
optimal separate selling.

We briefly relate our results to the literature on data-driven mechanism
design and robust multidimensional screening. In an unpublished dissertation
chapter \citep{Rosenthal2019}, we introduce a data-driven multidimensional
screening problem in which the agent knows his preferences and the
principal observes the joint distribution of choices across menus.
There, we allow for general preferences and design spaces and obtain
a partial characterization of the mechanisms that maximize the principal's
worst-case expected payoff over the preference distributions that
rationalize the observed choices. In the literature on robust multidimensional
screening, \citet{Carroll2017} studies a principal who knows the
marginal distributions of the agent's privately known valuations but
does not know their dependence. He shows that with additively separable
payoffs, it is robustly optimal to screen each dimension separately.
\citet{DebRoesler2024} study a principal who knows the joint distribution
of valuations but does not know what information the agent receives
about them. They show that when the distribution is exchangeable,
offering the grand bundle at a random price is robustly optimal. By
way of contrast, the principal in this paper observes unlinked choice
shares, and the decision makers' information may vary across menus
and differ from the agent's. To the best of our knowledge, we provide
the first complete solution to a data-driven multidimensional screening
problem in which the principal learns about valuations from choices
on arbitrary finite menus and faces no a priori restrictions on the
number or composition of the bundles she offers or on the functional
form of her price schedule.

The rest of the paper is organized as follows. We lay out the model
in Section \ref{Section model}, study rationalizability in Section
\ref{Section: rat}, and characterize all optimal mechanisms in Section
\ref{sec: optimal mechanism}. In Section \ref{sec: implications and extensions},
we study separate selling, determine when additional data are strictly
valuable to the principal, and relax the full support assumption.
We provide a thorough review of the literature in Section \ref{sec: related literature}
and conclude in Section \ref{sec: conclusions}. The appendix contains
the omitted proofs.

\section{\label{Section model}Model}

We give metric spaces their metric topologies and Borel $\sigma$-algebras.
We write $\Vert\cdot\Vert$ for the Euclidean norm on $\mathbb{R}^{k}$
and call a set $S\subset\mathbb{R}^{k}$ \emph{upward closed }if $(x+y)\in S$
whenever $x\in S$ and $y\geq0$. Vector inequalities hold coordinatewise.
In particular, $z>0$ means that $z_{i}>0$ for every $i$. Further,
we write $\Delta(X)$ for the set of all Borel probability measures
on metric space $X$ and $\delta_{x}$ for the degenerate distribution
at point $x$. Except where noted, \emph{almost every} and \emph{almost
everywhere} are with respect to Lebesgue measure.

\paragraph{Allocations and preferences}

The principal sells $d$ goods to the agent. Given nonnegative value
vector $\theta\in\mathbb{R}_{+}^{d}$; nonnegative quantity vector
$q\in\mathbb{R}_{+}^{d}$; monetary transfer $t\in\mathbb{R}_{+}$
from the agent to the principal; and continuously differentiable,
strictly convex, and nondecreasing cost function $c:\mathbb{R}_{+}^{d}\to\mathbb{R}$
satisfying $c(0)=0$, the agent's payoff and the principal's payoff
are respectively 
\begin{align*}
\theta\cdot q-t & , & t-c(q) & .
\end{align*}
The principal's costs satisfy the growth conditions
\begin{equation}
\Vert q\Vert\to\infty\implies\frac{c(q)}{\Vert q\Vert}\to\infty,\quad\frac{\log c(q)}{\Vert q\Vert}\to0,\label{Display: growth}
\end{equation}
in which we refer to the lower bound as \emph{superlinear }and the
upper bound as \emph{subexponential. }Given the linearity of the agent's
payoff in his allocation and the convexity of the principal's costs,
we restrict attention without loss of generality to deterministic
allocations.

All of our results extend immediately to the case in which the agent's
payoff is $\sum_{i}\theta_{i}v_{i}(q_{i})-t$, where each $v_{i}:\mathbb{R}_{+}\to\mathbb{R}_{+}$
is an increasing bijection. In this case, we make the change of variables
$y_{i}\equiv v_{i}(q_{i})$ and impose our assumptions on the transformed
cost function $y\mapsto c((v_{i}^{-1}(y_{i}))_{i})$. The vertical
mechanism then sells the goods in fixed proportions in the transformed
quantities $y_{i}$.

\paragraph{Information }

The agent's valuations $\theta$ have distribution $F$ with finite
first moments. An \emph{information structure }$(S,\pi)$ consists
of a metric space $S$ of messages and a probability kernel $\pi:\mathbb{R}_{+}^{d}\to\Delta(S)$.
The agent knows $F$ and $(S,\pi)$ and observes a message $s$ drawn
from $\pi(\cdot\mid\theta)$ before choosing from the mechanism. The
principal knows neither $F$ nor $(S,\pi)$ and does not observe $s$.
Given value distribution $F$ and information structure $(S,\pi)$,
we write $F_{\pi}(\cdot\mid s)$ for the agent's posterior beliefs
about $\theta$ after message $s$ and select $F_{\pi}(\cdot\mid s)$
to have a finite mean at every $s$. We write
\[
\mu_{\pi}(s\mid F)\equiv\int_{\mathbb{R}_{+}^{d}}\theta\D F_{\pi}(\theta\mid s)
\]
for the posterior mean and say that $F$ and $(S,\pi)$ \emph{induce}
the posterior mean distribution $G$ if $\mu_{\pi}(s\mid F)$ has
distribution $G$ when $\theta$ is drawn from $F$ and $s$ is drawn
from $\pi(\cdot\mid\theta)$.

\paragraph{Menus and mechanisms}

A \emph{mechanism} $\Gamma$ is a closed set of allocation--transfer
pairs $(q,t)\in\mathbb{R}_{+}^{d}\times\mathbb{R}_{+}$ that includes
the outside option $(0,0)$ and has uniformly bounded losses \looseness=-1\relax
\begin{equation}
\sup_{(q,t)\in\Gamma}\{c(q)-t\}<\infty.\label{display: bounded losses}
\end{equation}
Given a set of allocation--transfer pairs $\Gamma\subset\mathbb{R}_{+}^{d}\times\mathbb{R}_{+}$
and a posterior mean $\mu$, we write
\[
\mathcal{B}(\Gamma\mid\mu)\equiv\underset{(q,t)\in\Gamma}{\arg\max}\{\mu\cdot q-t\}
\]
for the set of solutions to the \emph{agent's problem}.

\paragraph{Data}

The principal observes data on the choices made by a fixed population
of decision makers from each of finitely many menus $M_{1},\ldots,M_{n}$,
where each $M_{i}$ is a nonempty finite subset of $\mathbb{R}_{+}^{d}\times\mathbb{R}_{+}$.\footnote{We allow for but do not require each $M_{i}$ to include the outside
option $(0,0)$. Under full support, the degenerate distribution at
zero rationalizes the data if and only if all alternatives on each
menu have the same price.} The agent is a representative member of this population. The principal
does not observe the joint distribution of choices across menus. She
views as possible any array $h\equiv(h_{1},\ldots,h_{n})$ of population
choice distributions in a nonempty, compact, and convex confidence
set $\mathcal{C}$. For every $h\in\mathcal{C}$ and every $i$, $h_{i}\in\Delta(M_{i})$
has full support.\footnote{In Section \ref{sec:relax}, we derive the optimal mechanism and characterize
optimal separate selling when the data allow zero choice shares.} Exact knowledge of the population choice distributions corresponds
to the special case $\mathcal{C}=\{h\}$.

The agent's valuations and those of the decision makers in the data
have the same distribution $F$. Before choosing from each menu, the
decision makers receive information about their valuations. They know
both $F$ and the information structure that generates their messages.
The principal knows neither. The information structure may differ
across menus and from the agent's. Ties are broken according to measurable
choice rules $\rho_{i}:\mathbb{R}_{+}^{d}\to\Delta(M_{i})$ that satisfy
\begin{equation}
\operatorname{supp}\rho_{i}(\cdot\mid\mu)\subset\mathcal{B}(M_{i}\mid\mu)\tag{optimality}\label{display: optimality}
\end{equation}
for every posterior mean $\mu\in\mathbb{R}_{+}^{d}$.
\begin{defn}
\label{def: rat}Value distribution $F$ \emph{rationalizes }the data
if there exist information structures $(S_{i},\pi_{i})$, choice rules
$\rho_{i}$, and posterior mean distributions $G_{i}$ such that (i)
$F$ and $(S_{i},\pi_{i})$ induce $G_{i}$ and (ii)
\begin{equation}
\left(\int_{\mathbb{R}_{+}^{d}}\rho_{1}(\cdot\mid\mu)\D G_{1}(\mu),\ldots,\int_{\mathbb{R}_{+}^{d}}\rho_{n}(\cdot\mid\mu)\D G_{n}(\mu)\right)\in\mathcal{C}.\tag{consistency}\label{eq: consistency}
\end{equation}
\end{defn}
The principal views any value distribution $F$ that rationalizes
the data as plausible. We write
\begin{align*}
\mathcal{F} & \equiv\{F\in\Delta(\mathbb{R}_{+}^{d})\mid F\text{ rationalizes the data and has finite first moments}\},\\
\mathcal{G} & \equiv\{G\in\Delta(\mathbb{R}_{+}^{d})\mid F,(S,\pi)\text{ induce }G\text{ for some \ensuremath{F\in\mathcal{F}} and some }(S,\pi)\}
\end{align*}
for the set of all such distributions and the set of all posterior
mean distributions that they might induce, respectively. We assume
throughout the paper that the data are rationalizable and characterize
rationalizability in the first part of our analysis. 

\paragraph{The principal's problem}

After observing the data, the principal selects a mechanism $\Gamma$.
The agent observes the message $s$, updates his beliefs, and chooses
from $\mathcal{B}(\Gamma\mid\mu_{\pi}(s\mid F))$, with ties resolved
adversarially.\footnote{By the maximum theorem for noncompact choice sets \citep[Theorem 1.17(a) and Corollary~7.42]{RockafellarWets1998},
the choice correspondence $\mathcal{B}(\Gamma\mid\cdot)$ is upper
hemicontinuous with nonempty compact values. Because $t-c(q)$ is
continuous, $\Pi(\Gamma\mid\cdot)$ is well defined and lower semicontinuous.} We~write\looseness=-1\relax
\begin{gather*}
\Pi(\Gamma\mid\mu)\equiv\min_{(q,t)\in\mathcal{B}(\Gamma\mid\mu)}\{t-c(q)\},\\
\Pi(\Gamma\mid G)\equiv\int_{\mathbb{R}_{+}^{d}}\Pi(\Gamma\mid\mu)\D G(\mu),\qquad\Pi(\Gamma)\equiv\inf_{G\in\mathcal{G}}\Pi(\Gamma\mid G)
\end{gather*}
for the principal's payoff given posterior mean $\mu$, her payoff
given posterior mean distribution $G$, and her payoff \emph{guarantee},
respectively. The principal evaluates $\Gamma$ against every $F\in\mathcal{F}$
and every information structure $(S,\pi)$. Since her expected payoff
depends on $F$ and $(S,\pi)$ only through the distribution $G$
they induce, the \emph{principal's~problem} is
\begin{equation}
\sup_{\Gamma}\;\inf_{G\in\mathcal{G}}\;\Pi(\Gamma\mid G).\label{eq: principal problem}
\end{equation}
The superlinearity assumption in \eqref{Display: growth} and the
loss bound \eqref{display: bounded losses} imply both that the principal's
guarantee $\Pi(\Gamma)$ is finite for every mechanism $\Gamma$ and
that the value of the principal's problem is itself finite. In Theorem
\ref{Theorem: optimal mechanism}, we confirm the supremum is attained.

\section{\label{Section: rat}Rationalizability}

We begin by characterizing the set 
\[
\mathcal{M}\equiv\left\{ \int_{\mathbb{R}_{+}^{d}}\theta\D F(\theta)\;\middle|\;F\in\mathcal{F}\right\} 
\]
of mean valuation vectors consistent with the choice data. By Bayes
plausibility, the mean of every $G\in\mathcal{G}$ belongs to $\mathcal{M}$.
Conversely, for any distribution $G$ on $\mathbb{R}_{+}^{d}$ with
mean in $\mathcal{M}$, we construct a rationalizing value distribution
$F$ and an information structure $(S,\pi)$ that jointly induce $G$.
For each menu $M_{i}$ and each $a\in M_{i}$, we write $\mu_{i}(a)$
for the mean valuation vector of the decision makers who chose $a$
under a candidate rationalization.
\begin{prop}
\label{Prop: M to G}(i) The set $\mathcal{M}$ is closed, convex,
and upward closed. Moment vector $m\in\mathbb{R}_{+}^{d}$ belongs
to $\mathcal{M}$ if and only if there exist a share array $h\in\mathcal{C}$
and maps $\mu_{i}:M_{i}\to\mathbb{R}_{+}^{d}$ such that, for each
$i$,
\begin{equation}
a\in\mathcal{B}(M_{i}\mid\mu_{i}(a))\qquad\text{for every }a\in M_{i},\label{eq: rationalizing posterior optimality}
\end{equation}
and
\begin{equation}
\sum_{a\in M_{i}}h_{i}(a)\mu_{i}(a)=m.\label{eq: rationalizing common means}
\end{equation}
(ii) The set $\mathcal{G}$ is convex and satisfies 
\[
\mathcal{G}=\left\{ G\in\Delta(\mathbb{R}_{+}^{d})\;\middle|\;\int_{\mathbb{R}_{+}^{d}}\mu\D G(\mu)\in\mathcal{M}\right\} .
\]
\end{prop}
Proposition \ref{Prop: M to G} implies that fully supported choice
data are rationalizable if and only if every menu $M_{i}$ contains
only alternatives that are optimal for some posterior belief about
$\theta$. More broadly, while the specific content of $\mathcal{M}$
as described by \eqref{eq: rationalizing posterior optimality}--\eqref{eq: rationalizing common means}
plays only a secondary role in much of our analysis, the confirmation
that $G$ belongs to $\mathcal{G}$ if and only if it satisfies a
well-behaved set of first-moment restrictions is central. 

\section{\label{sec: optimal mechanism}Optimal mechanisms}

Proposition \ref{Prop: M to G} reduces the principal's problem to
one in which she knows only that the mean of the agent's valuations
belongs to $\mathcal{M}$. In Section \ref{sec: principal mechanism},
we consider the counterfactual in which she knows this mean exactly.
We use pointwise virtual surplus maximization to derive an upper bound
on the principal's expected profit and seek the distribution of posterior
mean valuations that minimizes this bound subject to the mean constraint.
The multiplier on the mean constraint is precisely the bundle sold
in variable quantities by the vertical mechanism that attains the
bound. In this way, we associate with each bundle $z$ a vertical
mechanism $\Gamma(z)$ and an adversarial distribution $G(z)$ that
form a saddle point of the counterfactual problem when the known mean
coincides with that of $G(z)$.

In Section \ref{subsec: optimal mechanism solution}, we use the properties
of $\mathcal{M}$ established in Proposition \ref{Prop: M to G} to
identify a bundle $z^{*}$ for which the mean of $G(z^{*})$ minimizes
$m\cdot z^{*}$ over $m\in\mathcal{M}$. As we show, the corresponding
mechanism and adversarial distribution form a saddle point of the
principal's problem. In particular, randomization over mechanisms
is of no value to the principal.

Every optimal mechanism must attain the aforementioned upper bound
under $G(z^{*})$ and, as we demonstrate, must therefore contain $\Gamma(z^{*})$.
In Section \ref{sec: all optimal mechanisms}, we characterize precisely
which alternatives the principal might add to $\Gamma(z^{*})$ without
sacrificing her guarantee and determine the lowest price at which
any optimal mechanism offers a given bundle.

\subsection{\label{sec: principal mechanism}The fixed-mean problem}

Let $\mu(p)$ be a differentiable family of posterior means with index
$p$ uniformly distributed within the unit interval $[0,1)$ and $\Gamma$
a mechanism with a differentiable schedule of agent-optimal alternatives
$(q(p),t(p))\in\mathcal{B}(\Gamma\mid\mu(p))$. Write
\begin{align*}
U(p) & \equiv\mu(p)\cdot q(p)-t(p), & U'(p) & =\mu'(p)\cdot q(p), & v(p) & \equiv\mu(p)-(1-p)\mu'(p)
\end{align*}
for the agent's indirect utility, the associated envelope condition,
and the agent's virtual valuation, respectively. For purposes of this
heuristic derivation, we assume sufficient regularity to justify the
integrations by parts and changes in the order of integration, with
$(1-p)U(p)$ and $(1-p)\mu(p)$ vanishing as $p\uparrow1$. The formal
proof in Appendix \ref{app: proof adversarial distribution} does
not require these additional assumptions. Under this choice schedule,
the principal's expected profit is
\begin{equation}
\int_{0}^{1}[t(p)-c(q(p))]\D p=\int_{0}^{1}[v(p)\cdot q(p)-c(q(p))]\D p-U(0).\label{eq: virtual surplus profit}
\end{equation}
Because $U(0)\geq0$, maximizing $v(p)\cdot q-c(q)$ over $q\geq0$
for each $p$ yields an upper bound on the expected profit in \eqref{eq: virtual surplus profit}
for any given $\mu(\cdot)$. We look for the family of posterior means
$\mu(\cdot)$ that minimizes this bound subject to $\int_{0}^{1}\mu(p)\D p=m$.
We make the change of variables
\begin{equation}
(1-p)\mu(p)=\int_{p}^{1}v(s)\D s,\quad\int_{0}^{1}\mu(p)\D p=\int_{0}^{1}\xi(p)v(p)\D p,\quad\xi(p)\equiv-\log(1-p).\label{eq: up}
\end{equation}
\begingroup\emergencystretch=2em\relax{}By \eqref{eq: up}, nonnegativity
of the agent's posterior mean valuations requires that ${\int_{p}^{1}v(s)\D s\geq0}$
for every $p$. Retaining only the restriction on $v$ implied by
the mean constraint yields the relaxation
\begin{equation}
\min_{v(\cdot)}\;\max_{q(\cdot)\geq0}\;\int_{0}^{1}[v(p)\cdot q(p)-c(q(p))]\D p\quad\text{subject to}\quad\int_{0}^{1}\xi(p)v(p)\D p=m.\label{eq: lagrangian 1}
\end{equation}
For nonnegative multipliers $\lambda$, the Lagrangian associated
with \eqref{eq: lagrangian 1} is
\[
\int_{0}^{1}[v(p)\cdot(q(p)-\xi(p)\lambda)-c(q(p))]\D p+\lambda\cdot m.
\]
At allocation $q(p)=\xi(p)\lambda$, every virtual valuation $v(p)$
minimizes the integrand. At virtual valuation $v(p)=\nabla c(\xi(p)\lambda)$,
the strict convexity of the cost function $c$ implies allocation
$q(p)=\xi(p)\lambda$ uniquely maximizes the integrand. Since marginal
costs are nonnegative, the omitted nonnegativity constraints are satisfied.
Accordingly, the maps
\begin{align*}
q(p & \mid\lambda)\equiv\xi(p)\lambda, & v(p\mid\lambda) & \equiv\nabla c(q(p\mid\lambda))
\end{align*}
are a saddle point of the Lagrangian. The agent at index $p$ receives
$\xi(p)$ units of the bundle $\lambda$. Thus, the multiplier on
the mean constraint in \eqref{eq: lagrangian 1} determines the bundle
and the weight on the agent's virtual valuation in that constraint
determines the quantity. Since $p$ is uniformly distributed on $[0,1)$,
this quantity has the unit exponential distribution. The value of
the Lagrangian is therefore
\begin{align}
\lambda\cdot m-K(\lambda) & , & K(\lambda) & \equiv\int_{0}^{1}c(q(p\mid\lambda))\D p=\int_{0}^{\infty}e^{-\xi}c(\xi\lambda)\D\xi.\label{eq: averaged ray cost}
\end{align}
First, substituting $v(\cdot\mid\lambda)$ into \eqref{eq: up} yields
the candidate adversarial distribution 
\begin{align}
\mu(\xi & \mid\lambda)\equiv\int_{0}^{\infty}e^{-r}\nabla c((\xi+r)\lambda)\D r, & \Xi & \sim\text{Exp}(1), & G(\lambda) & \equiv\text{Law}(\mu(\Xi\mid\lambda)),\label{eq: posterior mean lambda}
\end{align}
where \eqref{eq: up} and the definition of $K$ yield
\[
\mathbb{E}[\mu(\Xi\mid\lambda)]=\int_{0}^{1}\xi(p)v(p\mid\lambda)\D p=\nabla K(\lambda).
\]
\par\endgroup
\begin{lem}
\label{Lemma: adversarial payoff bound} For every $\lambda\geq0$,
distribution $G(\lambda)$ has mean $\nabla K(\lambda)$. Every mechanism
$\Gamma$ satisfies
\begin{equation}
\Pi(\Gamma\mid G(\lambda))\leq\lambda\cdot\nabla K(\lambda)-K(\lambda).\label{eq: adversarial payoff bound}
\end{equation}
Equality in \eqref{eq: adversarial payoff bound} holds if and only
if
\[
\mathcal{B}(\Gamma\mid\mu(\xi\mid\lambda))=\left\{ \left(\xi\lambda,\int_{0}^{\xi}\mu(s\mid\lambda)\cdot\lambda\D s\right)\right\} \quad\text{for almost every }\xi\geq0.
\]
\end{lem}
Second, the equality condition in Lemma~\ref{Lemma: adversarial payoff bound}
suggests the vertical mechanism
\begin{align}
t(\xi;\lambda) & \equiv\int_{0}^{\xi}\mu(s\mid\lambda)\cdot\lambda\D s, & \Gamma(\lambda) & \equiv\{(\xi\lambda,t(\xi;\lambda))\mid\xi\geq0\}.\label{eq: ray payment}
\end{align}
By construction, the marginal price at quantity $\xi$ coincides with
the expected value of the bundle to an agent with posterior mean $\mu(\xi\mid\lambda)$.
In turn, substituting \eqref{eq: posterior mean lambda} into \eqref{eq: ray payment}
and changing the order of integration yields prices
\begin{equation}
t(\xi;\lambda)=\int_{0}^{\infty}e^{-r}c((\xi+r)\lambda)\D r-K(\lambda).\label{eq: principal bundle price}
\end{equation}

\begin{lem}
For\label{Lemma: principal mechanism} every $\lambda\geq0$, $\Gamma(\lambda)$
is a mechanism with payoff \interlinepenalty=10000\relax$\Pi(\Gamma(\lambda)\mid\mu)=\max\{0,\mu\cdot\lambda-K(\lambda)\}$
at every posterior mean $\mu$. For every distribution $G$ of posterior
means with finite first moments, its payoff is
\begin{equation}
\Pi(\Gamma(\lambda)\mid G)=\int_{\mathbb{R}_{+}^{d}}\max\{0,\mu\cdot\lambda-K(\lambda)\}\D G(\mu).\label{eq: principal payoff}
\end{equation}
In particular, $\Pi(\Gamma(\lambda)\mid G(\lambda))=\lambda\cdot\nabla K(\lambda)-K(\lambda)$.
\end{lem}
We now use $z$ to denote the bundle indexed by the multiplier $\lambda$
in \eqref{eq: ray payment}. Lemmas \ref{Lemma: adversarial payoff bound}
and \ref{Lemma: principal mechanism} jointly imply that
\[
\Pi(\Gamma\mid G(z))\leq\Pi(\Gamma(z)\mid G(z))\leq\Pi(\Gamma(z)\mid G)
\]
for every $z\geq0$, every mechanism $\Gamma$, and every posterior
mean distribution $G$ with expected value $\nabla K(z)$. Accordingly,
$(\Gamma(z),G(z))$ is a saddle point of the counterfactual problem
in which the average valuation is known to be $\nabla K(z)$.

\subsection{\label{subsec: optimal mechanism solution}The vertical mechanism}

For an arbitrary bundle $z$, the data need not be consistent with
$G(z)$. Even when they are, the population's average valuation of
$z$ might be less than $z\cdot\nabla K(z)$.

For any given mean $m$, \eqref{eq: principal payoff} and Jensen's
inequality imply that $\delta_{m}$ minimizes the principal's expected
payoff under $\Gamma(z)$. By Proposition \ref{Prop: M to G}, $\delta_{m}$
is consistent with the data for every $m\in\mathcal{M}$. Accordingly,
for every $z\geq0$,
\[
\Pi(\Gamma(z))=\max\left\{ 0,\min_{m\in\mathcal{M}}z\cdot m-K(z)\right\} .
\]

Maximizing this expression over $z$ identifies an optimal mechanism
within the family constructed in Section \ref{sec: principal mechanism}.
To establish optimality among all mechanisms, we seek a saddle point
$(z^{*},m^{*})$ of the finite-dimensional problem
\begin{align}
\max_{z\geq0}\;\min_{m\in\mathcal{M}}\;z\cdot m-K(z)=z^{*}\cdot m^{*}-K(z^{*}) & =\min_{m\in\mathcal{M}}\;\max_{z\geq0}\;z\cdot m-K(z)\label{Display: finite dim}
\end{align}
satisfying $m^{*}=\nabla K(z^{*})$. By Lemma \ref{Lemma: adversarial payoff bound},
$m^{*}$ is then the mean of $G(z^{*})$, so Proposition \ref{Prop: M to G}
implies that $G(z^{*})$ is consistent with the data. Since $m^{*}$
minimizes $m\cdot z^{*}$ over $\mathcal{M}$, the guarantee of $\Gamma(z^{*})$
coincides with the upper bound in \eqref{eq: adversarial payoff bound}
on the expected profit of any mechanism under $G(z^{*})$.
\begin{thm}
\label{Theorem: optimal mechanism}There is exactly one saddle point
$(z^{*},m^{*})$ of \eqref{Display: finite dim} satisfying
\begin{align*}
m^{*} & =\nabla K(z^{*}).
\end{align*}
The corresponding pair $(\Gamma(z^{*}),G(z^{*}))$ is a saddle point
of \eqref{eq: principal problem} with value
\begin{align*}
\Pi(\Gamma(z^{*})\mid G(z^{*})) & =z^{*}\cdot m^{*}-K(z^{*}).
\end{align*}
Every optimal mechanism $\Gamma$ contains $\Gamma(z^{*})$.
\end{thm}
Under the saddle-point distribution $G(z^{*})$, every optimal mechanism
$\Gamma$ attains the bound in Lemma \ref{Lemma: adversarial payoff bound}.
Thus, $(\xi z^{*},t(\xi;z^{*}))\in\Gamma$ for almost every $\xi$.
Since $\Gamma$ is closed and $t(\cdot;z^{*})$ is continuous, $(\xi z^{*},t(\xi;z^{*}))\in\Gamma$
for every $\xi\geq0$.

By \eqref{Display: finite dim} and \eqref{eq: averaged ray cost},
in choosing a bundle $z$ the principal trades off the lowest average
willingness to pay for $z$ consistent with the purchase data against
the expected cost of producing $\Xi$ units of $z$, where $\Xi$
has the unit exponential distribution. When $z^{*}\ne0$, the agent
purchases $\Xi$ units of $z^{*}$ under $G(z^{*})$. Moreover, since
this same distribution of posterior means bounds the principal's payoff
under every mechanism, randomizing over mechanisms cannot improve
her guarantee.

Return to the motivating example in Section~\ref{sec: introduction}.
By Proposition \ref{Prop: M to G}, the data impose only the restriction
$m_{1}+m_{2}\geq4$ on the mean, so that \eqref{Display: finite dim}
reduces to maximizing $4\min\{z_{1},z_{2}\}-K(z)$. Since the Seller's
costs are increasing in each component, the bundle $(b,b)$ minimizes
$K(z)$ among all bundles with $\min\{z_{1},z_{2}\}=b$. By \eqref{eq: averaged ray cost},
$K(b,b)=2b^{2}$, so maximizing $4b-2b^{2}$ yields $z^{*}=(1,1)$.
By \eqref{eq: principal bundle price}, the price of $\xi$ units
of this bundle is $\xi^{2}+2\xi$. This bundle and price schedule
remain optimal whenever $c(\xi,\xi)=\xi^{2}$ for every $\xi\geq0$.

For the cost function in Section \ref{sec: introduction}, \eqref{eq: posterior mean lambda}
yields $\mu(\xi\mid z^{*})=(1+\xi,1+\xi)$. Since $\Xi$ has mean
one, $m^{*}=(2,2)$. At posterior mean $(2,2)$, the Buyer declines
the historical offer but purchases one unit of each good for $3$
under the vertical mechanism. By \eqref{eq: adversarial payoff bound},
no mechanism yields the Seller an expected profit greater than $4-2=2$
under $G(z^{*})$. This is precisely the guarantee we calculated in
Section \ref{sec: introduction}.

\subsection{\label{sec: all optimal mechanisms}All optimal mechanisms}

It remains to determine which alternatives the principal may add to
the vertical mechanism while preserving her guarantee.
\begin{thm}
\label{thm: all optimal mechanisms}A mechanism $\Gamma$ is optimal
\interlinepenalty=10000\relax{}if and only if, at every posterior
mean $\mu\in\mathbb{R}_{+}^{d}$,
\begin{equation}
\Pi(\Gamma\mid\mu)\geq\mu\cdot z^{*}-K(z^{*}).\tag{OPT}\label{eq: optimal choice profit}
\end{equation}
\end{thm}
By~Lemma~\ref{Lemma: principal mechanism}, wherever $\Gamma(z^{*})$
yields the principal a positive profit, \eqref{eq: optimal choice profit}
requires that $\Gamma$ yield her at least as much. Elsewhere, \eqref{eq: optimal choice profit}
limits the loss she might incur. In particular, an alternative sold
at a strictly positive profit costs the principal her guarantee if
it displaces a more profitable sale under $\Gamma(z^{*})$.

To see why the bound applies even outside the support of $G(z^{*})$,
assign probability $\varepsilon$ to a given posterior mean $\mu$
and the remaining probability to $G(w_{\varepsilon})$. For the choice
of $w_{\varepsilon}$ in Appendix \ref{app: proof all optimal mechanisms},
the mixture is feasible and the upper bound in Lemma \ref{Lemma: adversarial payoff bound}
implies that every optimal mechanism $\Gamma$ satisfies $\Pi(\Gamma\mid\mu)\geq w_{\varepsilon}\cdot\mu-K(w_{\varepsilon})$.
Since $w_{\varepsilon}\to z^{*}$ as $\varepsilon\downarrow0$, \eqref{eq: optimal choice profit}
follows. Conversely, integrating the pointwise bound against any feasible
distribution yields at least the optimal guarantee.

We now derive a sharp lower bound on the price of any bundle the mechanism
offers in other proportions. For each $q\geq0$, define 
\begin{equation}
T(q)\equiv\int_{0}^{\infty}e^{-r}c(q+rz^{*})\D r-K(z^{*}).\label{eq: prices for all bundles}
\end{equation}
By \eqref{eq: principal bundle price}, $T(\xi z^{*})=t(\xi;z^{*})$
for every $\xi\geq0$.
\begin{cor}
Every \label{cor: prices for all bundles}alternative $(q,t)$ in
every optimal mechanism satisfies $t\geq T(q)$, and the mechanism
that offers every bundle $q$ at price $T(q)$ is optimal.
\end{cor}
Consequently, at every posterior mean the agent obtains his lowest
payoff among optimal mechanisms under $\Gamma(z^{*})$ and his highest
payoff when every bundle is offered at price $T(q)$.

\begingroup\interlinepenalty=10000\relax{}To see why the price bound
alone does not suffice for optimality, return to the motivating example
in Section \ref{sec: introduction}. By \eqref{eq: prices for all bundles},
$T(q)=c(q)+q_{1}+q_{2}$. Suppose the Seller augments $\Gamma(z^{*})$
by offering $(1,0)$ at price $T(1,0)=3/2$. At posterior mean $(4,0)$,
the Buyer switches from $(1,1)$ to $(1,0)$, increasing his payoff
from $1$ to $5/2$ and reducing the Seller's profit from $2$ to
$1$. Since the data admit a distribution of posterior means concentrated
at $(4,0)$, the Seller's guarantee is at most $1$.

Suppose instead that the Seller adds every bundle $(1,0)+\xi z^{*}$,
$\xi\geq0$, at its lowest price. If the Buyer chooses $q$, he weakly
prefers it to $q+hz^{*}$ for every $h>0$. Thus, $\mu_{1}+\mu_{2}\leq q_{1}+q_{2}+2$,
and the Seller's profit $q_{1}+q_{2}$ satisfies \eqref{eq: optimal choice profit}.\par\endgroup

\section{\label{sec: implications and extensions}Implications and extensions}

\subsection{\label{Section: separate}Separate selling}

In the motivating example, suppose the Seller charges $x^{2}/2+x$
for $x$ units of either good. Since the price of every bundle $q$
is then $T(q)$, separate selling is optimal by Corollary \ref{cor: prices for all bundles}.
We first characterize when separate selling is optimal for the observed
data and then ask which properties of the principal's costs ensure
its optimality for every finite historical dataset.

For menus $A$ and $B$ covering disjoint sets of goods, define 
\[
A\oplus B\equiv\left\{ \bigl((q,q'),t+t'\bigr)\;\middle|\;(q,t)\in A,\ (q',t')\in B\right\} .
\]
A mechanism is \emph{separate} if it equals $\bigoplus_{i=1}^{d}\Gamma_{i}$,
where each $\Gamma_{i}$ is a closed one-good menu in $\mathbb{R}_{+}\times\mathbb{R}_{+}$
containing its own outside option $(0,0)$. A separate mechanism must
satisfy the loss bound \eqref{display: bounded losses} for the actual
cost $c$.

To debundle the vertical mechanism, we first apportion the cost of
producing each quantity of the bundle among the goods it contains.
We do so by matching each good's marginal cost as production expands
in the proportions of the bundle. Fix a composition $z\geq0$, write
$J(z)\equiv\{i\mid z_{i}>0\}$, and define 
\begin{equation}
c_{i}(q_{i};z)\equiv\int_{0}^{q_{i}}\partial_{i}c\!\left(\frac{r}{z_{i}}z\right)\D r,\qquad q_{i}\geq0,\quad i\in J(z).\label{eq: separate reference costs}
\end{equation}
By construction, 
\begin{equation}
c_{i}'(\xi z_{i};z)=\partial_{i}c(\xi z),\qquad\xi\geq0,\quad i\in J(z),\label{eq: separate reference marginal costs}
\end{equation}
and hence 
\begin{equation}
\sum_{i\in J(z)}c_{i}(\xi z_{i};z)=\int_{0}^{\xi}\sum_{i\in J(z)}z_{i}\partial_{i}c(rz)\D r=c(\xi z)\label{eq: separate ray identity}
\end{equation}
for every $\xi\geq0$, where the final equality follows from the chain
rule and $c(0)=0$.

Under separate selling, however, the agent need not purchase the goods
in these proportions. For other proportions, the sum of the one-good
costs may differ from the cost of producing his allocation. Write
$J^{*}\equiv J(z^{*})=\{i\mid z_{i}^{*}>0\}$ for the goods in the
optimal bundle. 
\begin{prop}
An \label{prop: separate}optimal separate mechanism exists if and
only if\label{prop: optimal separate selling} \postdisplaypenalty=10000\relax
\begin{equation}
c(q)\leq\sum_{i\in J^{*}}c_{i}(q_{i};z^{*})\tag{SC}\label{eq: separate cost condition}
\end{equation}
for every $q\geq0$ with $q_{i}=0$ whenever $z_{i}^{*}=0$. When
\eqref{eq: separate cost condition} holds, an optimal separate mechanism
is $\Gamma^{\mathrm{sep}}(z^{*})\equiv\bigoplus_{i}\Gamma_{i}(z^{*})$,
where 
\begin{equation}
\Gamma_{i}(z^{*})\equiv\left\{ \left(q_{i},\int_{0}^{\infty}e^{-r}\left[c_{i}(q_{i}+rz_{i}^{*};z^{*})-c_{i}(rz_{i}^{*};z^{*})\right]\D r\right)\;\middle|\;q_{i}\geq0\right\} \label{eq: explicit optimal separate menus}
\end{equation}
for $i\in J^{*}$, and $\Gamma_{i}(z^{*})\equiv\{(0,0)\}$ otherwise.
Every optimal separate mechanism contains $\Gamma^{\mathrm{sep}}(z^{*})$.
\end{prop}
$\Gamma^{\mathrm{sep}}(z^{*})$ debundles the vertical mechanism $\Gamma(z^{*})$.
By~\eqref{eq: principal bundle price} and~\eqref{eq: separate ray identity},
at $q=\xi z^{*}$ the one-good prices in~\eqref{eq: explicit optimal separate menus}
sum to $t(\xi;z^{*})$ and \eqref{eq: separate cost condition} holds
with equality. The data enter the criterion through the composition
$z^{*}$.

To see why \eqref{eq: separate cost condition} is sufficient, apply
Lemma \ref{Lemma: principal mechanism} to each of the one-good mechanisms
in \eqref{eq: explicit optimal separate menus} using the corresponding
one-good cost. By \eqref{eq: separate ray identity}, the resulting
affine lower bounds on profit sum to the right-hand side of \eqref{eq: optimal choice profit}.
Since \eqref{eq: separate cost condition} requires that costs $c(q)$
not exceed the sum of the one-good costs $\sum_{i\in J^{*}}c_{i}(q_{i};z^{*})$,
the principal's actual profit satisfies \eqref{eq: optimal choice profit}.

To see why \eqref{eq: separate cost condition} is necessary, suppose
a separate mechanism is optimal. By the equality condition in Lemma
\ref{Lemma: adversarial payoff bound}, it must induce the same purchases
as $\Gamma(z^{*})$ almost surely under the adversarial distribution
of Theorem \ref{Theorem: optimal mechanism}. In turn, the one-good
incentive constraints determine the prices in \eqref{eq: explicit optimal separate menus}.
At posterior mean $\mu(\xi\mid z^{*})$, it is optimal for the agent
to purchase $\xi z_{i}^{*}$ units of each good $i$. Since prices
are separate, varying $\xi$ independently across goods yields a posterior
mean at which any given bundle $q$ of the goods in $J^{*}$ is optimal
for the agent. For the sale of $q$ at these prices and this posterior
mean, \eqref{eq: optimal choice profit} reduces to \eqref{eq: separate cost condition}.

When is separate selling optimal for every historical dataset? A sufficient
condition is that producing more of one good never lowers the marginal
cost of another. We say that $c$ has \emph{pairwise increasing differences}
if $\partial_{i}c(q)$ is nondecreasing in $q_{j}$ for every $i\ne j$,
holding all other quantities fixed.\Needspace{5\baselineskip}
\begin{prop}
\label{prop: separate increasing differences}With two goods, separate
selling is optimal for every finite historical dataset if and only
if $c$ has increasing differences. With three or more goods, it suffices
that $c$ have pairwise increasing differences. In particular, separate
selling is optimal for every finite historical dataset if costs are
additively separable.
\end{prop}
Consider producing a bundle $q$ of the goods in $J^{*}$ by expanding
production in the proportions of $z^{*}$ and stopping production
of each good $i$ once its quantity reaches $q_{i}$. Under pairwise
increasing differences, the marginal cost of each good still in production
is no greater than it would be had production of all goods continued
in the original proportions. Integrating yields \eqref{eq: separate cost condition}.

Conversely, for each strictly positive bundle $z$, we construct a
single-menu dataset for which $z^{*}=z$. Thus, if separate selling
is optimal for every dataset, \eqref{eq: separate cost condition}
must hold at every strictly positive composition. With two goods,
these inequalities imply increasing differences. We present both arguments
in Appendix \ref{app: proof increasing differences}.

In the motivating example, $\Gamma^{\mathrm{sep}}(z^{*})$ offers
every bundle $q$ at price $T(q)$. To see why this need not be the
case, suppose $c(q)=(q_{1}^{2}+q_{2}^{2})/2+\beta q_{1}q_{2}$, where
$0<\beta<1$. If both goods are in the optimal bundle, \eqref{eq: separate reference costs}
yields
\[
\sum_{i=1}^{2}c_{i}(q_{i};z^{*})-c(q)=\frac{\beta}{2z_{1}^{*}z_{2}^{*}}(z_{2}^{*}q_{1}-z_{1}^{*}q_{2})^{2}.
\]
The right-hand side is unchanged if we replace $q$ by $q+rz^{*}$.
Thus, by \eqref{eq: prices for all bundles} and \eqref{eq: explicit optimal separate menus},
it is also the amount by which the price of $q$ under $\Gamma^{\mathrm{sep}}(z^{*})$
exceeds $T(q)$. The two optimal mechanisms agree on prices only for
the bundles offered by the vertical mechanism.

We conclude with two comments about the relationship between Proposition~\ref{prop: optimal separate selling}
and \citet{Carroll2017}.

First, \citet[Theorem 2.1]{Carroll2017} shows that with additively
separable payoffs and known valuation marginals, selling separately
is optimal under uncertainty about their dependence. In his model,
every coupling of the marginals yields the same expected profit under
separate selling.

Our data generally leave the marginal distributions of the agent's
posterior mean valuations undetermined. Suppose, however, that the
principal learns that these marginals coincide with those of $G(z^{*})$.
Every coupling of these marginals has mean $m^{*}$ and hence belongs
to $\mathcal{G}$. Thus, whenever \eqref{eq: separate cost condition}
holds, $(\Gamma^{\mathrm{sep}}(z^{*}),G(z^{*}))$ remains a saddle
point. Under $\Gamma^{\mathrm{sep}}(z^{*})$, all such couplings yield
the same expected revenue but, with nonadditive costs, need not yield
the same expected profit. Indeed, \eqref{eq: separate cost condition}
holds with equality almost surely under $G(z^{*})$, so this coupling
maximizes expected production costs.

Second, \citet[Proposition 3.1]{Carroll2017} shows that in his regular
monopoly pricing example the comonotone coupling of the given marginals
is adversarial. Here, the choice data and the principal's costs jointly
determine the marginals of $G(z^{*})$. When \eqref{eq: separate cost condition}
holds, the posterior mean valuations of the goods in $J^{*}$ are
increasing in the same draw $\xi$ and hence are comonotone.

\subsection{\label{sec: value of additional data}The value of additional data}

Additional choice data strictly raise the principal's guarantee if
and only if they change the optimal bundle. To see why, suppose the
additional data reduce the set of rationalizing means to $\mathcal{M}'\subseteq\mathcal{M}$.
If $m^{*}\in\mathcal{M}'$, the original adversarial distribution
remains feasible and neither the optimal bundle nor the guarantee
changes. Otherwise, since $\nabla K(z^{*})=m^{*}\notin\mathcal{M}'$,
Theorem \ref{Theorem: optimal mechanism} implies that $z^{*}$ is
no longer optimal. The new optimal bundle therefore strictly outperforms
$z^{*}$, which still yields at least the original guarantee.

Suppose the principal adds data from a menu offering a nonzero bundle
$a\geq0$ at price $p>0$ and the outside option. She knows the purchase
share $\alpha\in(0,1)$ exactly, and the set of possible shares on
the original menus remains $\mathcal{C}$. The average valuation of
$a$ among those who purchase it is at least $p$, so $a\cdot m\geq\alpha p$
for every rationalizing mean $m$. Conversely, for any $m\in\mathcal{M}$
satisfying this inequality, posterior means $m/\alpha$ at purchase
and $0$ at nonpurchase rationalize the additional observation and
average to $m$. By Proposition \ref{Prop: M to G}, the set of rationalizing
means becomes
\[
\mathcal{M}'=\{m\in\mathcal{M}\mid a\cdot m\geq\alpha p\}.
\]

\begin{prop}
The \label{prop: binary choice experiments}principal's optimal guarantee
rises strictly if and only if $\alpha p>a\cdot m^{*}$, where $m^{*}$
is the mean in Theorem \ref{Theorem: optimal mechanism} for the original
data. If the guarantee rises, the new optimal bundle includes every
good $i$ with $a_{i}>0$.
\end{prop}
The cutoff compares the revenue per decision maker $\alpha p$ from
the additional offer with average willingness to pay for $a$ under
the original adversarial distribution. If the guarantee rises strictly,
\eqref{Display: finite dim} implies that the additional data raise
the lowest average willingness to pay for the new optimal bundle.
Consider any bundle $z$ that omits a good $i$ in $a$. Since $\mathcal{M}$
is upward closed, increasing $m_{i}$ alone is sufficient to satisfy
the new restriction $a\cdot m\geq\alpha p$ without changing $z\cdot m$.
Thus, the additional data leave the lowest average willingness to
pay for $z$ unchanged. In other words, the omitted good alone might
account for any additional value of $a$ needed to rationalize the
observed purchase share.\looseness=-1\relax

Return to the motivating example in Section~\ref{sec: introduction}
and suppose the Seller learns that half the Consumers purchased one
unit of the first good when offered it alone at price $6$. The additional
restriction $m_{1}\geq3$ rules out the original adversarial mean
$(2,2)$ derived in Section \ref{subsec: optimal mechanism solution}.
While the additional data leave the tight lower bound on average willingness
to pay for $(1,1)$ unchanged at $4$, they are informative about
the division of that value between the two goods.\looseness=-1\relax

Indeed, the tight lower bound on average willingness to pay for an
arbitrary bundle $z$ is now $3z_{1}+\min\{z_{1},z_{2}\}$, which
exceeds the original bound $4\min\{z_{1},z_{2}\}$ if and only if
$z_{1}>z_{2}$. Since $K(z)=z_{1}^{2}+z_{2}^{2}$, maximizing \eqref{Display: finite dim}
yields the optimal bundle $(3/2,1/2)$ and hence the adversarial mean
$(3,1)$. The Seller now offers three units of the first good for
each unit of the second, and her guarantee rises from $2$ to $5/2$.

\subsection{\label{sec:relax}Relaxing full support}

We now relax the assumption that each $h\in\mathcal{C}$ has full
support. As we show, the main conclusions of Theorem~\ref{Theorem: optimal mechanism}
still hold.

In the example of Section \ref{sec: value of additional data}, suppose
the price at which the first good was offered alone was $1$ instead
of $6$. Let $\alpha\in[0,1)$ denote the fraction of Consumers who
purchased it. For any $\alpha>0$, the only additional restriction
is $m_{1}\geq\alpha$. However small their share, the participating
Consumers might account for the entire population mean valuation of
the first good. If no one purchased it, on the other hand, almost
every Consumer's posterior mean valuation of the first good was at
most $1$, so that $m_{1}\leq1$.

In characterizing $\mathcal{M}$ in Proposition \ref{Prop: M to G}(i),
we now assign a posterior mean $\mu_{i}(a)$ only to alternatives
$a\in\operatorname{supp}h_{i}$. While only these alternatives enter
the average in \eqref{eq: rationalizing common means}, each must
be optimal in \eqref{eq: rationalizing posterior optimality} relative
to all of $M_{i}$, including the alternatives no one chose. The set
$\mathcal{M}$ remains convex but need no longer be upward closed.
Proposition \ref{Prop: M to G}(ii) continues to hold.

In Theorem \ref{Theorem: optimal mechanism}, upward closure ensures
the existence of a saddle point with $m^{*}=\nabla K(z^{*})$. Even
without upward closure, the first-order conditions in \eqref{Display: finite dim}
imply that $m_{i}^{*}\leq\partial_{i}K(z^{*})$, with equality whenever
$z_{i}^{*}>0$. Thus, to obtain a distribution with mean $m^{*}$
from $G(z^{*})$, we need only scale down the agent's posterior mean
valuations of goods absent from the optimal bundle. Doing so leaves
his willingness to pay for every quantity of that bundle unchanged.
In Appendix~\ref{Appendix: zero choice shares}, we show that replacing
$\mathcal{M}$ by its closure $\overline{\mathcal{M}}$ leaves the
guarantee of every mechanism unchanged.\looseness=-1\relax\Needspace{3\baselineskip}
\begin{prop}
There\label{prop:relax} exists a saddle point $(z^{*},m^{*})$ of
\eqref{Display: finite dim} with $\overline{\mathcal{M}}$ in place
of $\mathcal{M}$. For any such pair, there exists a distribution
$G^{*}$ with mean $m^{*}$ such that $(\Gamma(z^{*}),G^{*})$ is
a saddle point of \eqref{eq: principal problem} when the infimum
is taken over all distributions with means in $\overline{\mathcal{M}}$.
The mechanism $\Gamma(z^{*})$ solves \eqref{eq: principal problem}
with guarantee $z^{*}\cdot m^{*}-K(z^{*})$. Further, every optimal
mechanism contains $\Gamma(z^{*})$, and an optimal separate mechanism
exists if and only if \eqref{eq: separate cost condition} holds.
\end{prop}
If all arrays in $\mathcal{C}$ have the same support on each menu,
as is necessarily the case if the principal knows the shares exactly,
$\mathcal{M}$ is closed and $(\Gamma(z^{*}),G^{*})$ is a saddle
point of~\eqref{eq: principal problem} itself.

As we show in Appendix \ref{Appendix: zero choice shares}, \eqref{eq: optimal choice profit}
remains sufficient for optimality. Conversely, every optimal mechanism
satisfies \eqref{eq: optimal choice profit} at each posterior mean
to which some distribution with mean $m^{*}$ assigns positive probability.
In particular, Theorem \ref{thm: all optimal mechanisms} and Corollary
\ref{cor: prices for all bundles} continue to hold if $m_{i}^{*}>0$
for every good $i$. Otherwise, both the profit bound and the price
bound may fail even if the principal knows the shares exactly.

Return to the example. Since $K(z)=z_{1}^{2}+z_{2}^{2}$, the inner
maximum on the right-hand side of \eqref{Display: finite dim} is
$(m_{1}^{2}+m_{2}^{2})/4$, attained at $z=m/2$. By Proposition \ref{prop:relax},
the Seller's guarantee is the minimum of this expression over $\overline{\mathcal{M}}$.
For every $\alpha>0$, the original adversarial mean $(2,2)$ remains
feasible, so neither the optimal bundle $(1,1)$ nor the Seller's
guarantee of $2$ changes. At $\alpha=0$, the adversarial mean is
$(1,3)$, the optimal bundle is $(1/2,3/2)$, and the guarantee rises
discontinuously to $5/2$. Thus, learning that no Consumer purchased
the first good at price $1$ is just as valuable to the Seller as
learning that half the Consumers purchased it at price $6$, but the
proportions of the two goods in the optimal bundle are reversed. If
the Seller learns only that $\alpha\leq\varepsilon$, her guarantee
remains $2$ for every $\varepsilon>0$.\looseness=-1\relax

\section{\label{sec: related literature}Related literature}

In the classical multidimensional screening problem, the agent knows
his valuations and the principal knows their joint distribution \citep{armstrong,rochetschone}.
Characterizing optimal mechanisms in this setting is notoriously difficult.
Here, the principal knows neither how the agent's valuations are distributed
nor what information he possesses about them. We obtain an explicit
solution in which it suffices to screen the agent on the basis of
his posterior expected valuation of a single bundle of goods. In our
model, this simplicity arises as an endogenous feature of robustly
optimal mechanisms.

Our vertical mechanism has a counterpart in \citet[Proposition~6]{yang}.
The author shows that it is optimal to offer different qualities of
the grand bundle if the vector of relative valuations of the smaller
bundles is stochastically nondecreasing in the valuation of the grand
bundle. Here, both the goods that comprise the optimal bundle and
the proportions in which they enter it depend on the purchase data
and the principal's costs.

\paragraph{Robust multidimensional screening}

In \citet{Rosenthal2019}, we ask whether the principal does strictly
better by designing a new mechanism than by replicating the most profitable
of the choice environments in her data. There, the agent knows his
preferences and the principal observes the joint distribution of choices
across menus. In particular, replicating a choice environment also
replicates the distribution of choices made in that environment. Here,
even if the principal knows the choice shares on each menu exactly,
the agent's information might differ from that of the decision makers
in her data. In Section~\ref{sec: introduction}, for instance, half
the Consumers purchase the bundle at a price of $8$ and yet the Buyer
might decline the same offer with probability one.

In the earlier paper, we allow for much more general preferences and
design spaces. The price of this generality is that we obtain only
a partial characterization of optimal mechanisms, along with examples
and solutions in restrictive special cases. In this paper, we work
with linear preferences, take the entire nonnegative orthant as the
allocation space, and characterize all optimal mechanisms for arbitrary
finite historical menus.

\citet{Carroll2017} shows that when payoffs are additively separable
and the principal knows the marginal distributions of the agent's
valuations but is uncertain about their dependence, it is robustly
optimal to sell the goods separately. In our model, separate selling
is optimal for every dataset whenever the principal's costs exhibit
pairwise increasing differences, even though the principal generally
does not know the marginal distributions of the agent's posterior
mean valuations. She need not benefit from learning them. As we show
in Section~\ref{Section: separate}, if these marginals coincide
with those of the adversarial distribution of Theorem~\ref{Theorem: optimal mechanism},
the same separate selling mechanism is optimal and yields the same
guarantee with and without this information.

More generally, while Carroll takes the principal's belief set as
given, we derive it from choice data. On the other hand, while our
model allows for rich interactions in production costs, our assumption
that the agent's utility is linear in his allocation is considerably
more restrictive than Carroll's assumption of additive separability.

\begingroup\clubpenalties 1 10000\relax{}\citet[Proposition~1]{Du2018}
studies the sale of a single good when the principal knows the distribution
of the agent's valuation but is uncertain about the agent's information.
The author shows that it is robustly optimal to offer the good at
a random price. \citet{DebRoesler2024} extend this analysis to the
sale of multiple goods and show that when the joint distribution of
valuations is exchangeable, it is robustly optimal to offer the grand
bundle at a random price.

Of particular interest is the role of exchangeability in their analysis.
Given any signal about the agent's valuations, the authors construct
a second signal that depends on these valuations only through their
sum. The two signals induce the same distribution of posterior expected
valuations of the grand bundle. By exchangeability, under the second
signal the agent's posterior expected valuations of the individual
goods coincide. In our model, we impose no symmetry on the distribution
of valuations. Nevertheless, under the optimal vertical mechanism,
any two agents with the same posterior expected valuation of the optimal
bundle make the same purchase, however much their posterior expected
valuations of its components differ.\par\endgroup

Elsewhere, \citet{bergemanndeb} study the sale of several divisible
services when the principal knows the mean of total demand. Their
agent knows the distribution of his demand for the individual services
but commits to a contract before learning its realization. The authors
show that it is optimal to require a minimum expenditure and price
additional usage at cost. In our model, the agent learns about his
valuations before deciding whether to participate. In particular,
an agent who learns that he values all the goods at zero pays nothing.

\citet{CheZhong2025} specify the principal's information about the
agent's valuations relative to an exogenously specified partition
of the goods into categories. In their Theorem~4, they derive conditions
under which it is robustly optimal to bundle the goods in each category
and sell the resulting bundles separately. Consider the case in which
all goods belong to a single category. As in our motivating example,
the principal's information restricts the distribution of the agent's
valuation of the grand bundle but is silent about the division of
that value across goods. There, the agent's valuation of the grand
bundle determines the probability with which he receives it. Here,
his posterior expected valuation of the optimal bundle determines
the quantity he purchases. More generally, the historical bundles
in our data may overlap, and the composition of the optimal bundle
is itself an endogenous feature of the solution.

\paragraph{Data-driven mechanism design}

In related work, we use revealed preference to study contract design
\citep{BurkettRosenthal2024} and persuasion \citep{Rosenthal2026DDP}.
In the former, the principal chooses a contract to maximize her worst-case
expected profit over all technologies that rationalize the output
distributions observed under earlier contracts. In the latter, the
sender chooses a signal to maximize her worst-case expected payoff
over all priors that rationalize the observed distribution of actions.
In both the persuasion problem and the present one, the information
structures that generated the data are unknown. The sender designs
the counterfactual information structure, whereas the principal in
this paper evaluates each mechanism against all possible information
structures for the agent.

Several papers study pricing and assortment decisions using historical
purchases. \citet*{AllouahBahamouBesbes2023} study the sale of an
indivisible good where, as in our motivating example, the principal
observes the fraction of consumers who purchased it at a single historical
price. The authors take as their benchmark the expected revenue the
principal would earn if she knew the distribution of valuations. They
characterize the largest fraction of this benchmark that a possibly
randomized pricing policy guarantees uniformly across the distributions
the principal considers possible.

In a ridesharing experiment studied by \citet*{HickmanListMuirSun2026},
randomly selected consumers received a discount on every ride. The
authors use the resulting data to bound the profits from selling the
same discount for a fixed fee.

For any given assortment, \citet*{FariasJagabathulaShah2013} compute
the minimum expected revenue over all distributions of product rankings
consistent with historical purchase shares. While \citet{Sturt2025}
takes the revenue from each product as given and chooses the assortment
that maximizes this guarantee, \citet*{ChenCireHuLagzi2023} take
the assortment as given and choose prices. In the latter paper, the
principal uses the prices each agent faced to determine which valuations
rationalize his purchase and chooses new prices to maximize her worst-case
expected revenue.

In all three papers, the set of available products is exogenously
specified. In our model, the choice data and the principal's costs
determine both the composition of the optimal bundle and the price
of each quantity. Selling this bundle alone in variable quantities
is robustly optimal among all multidimensional screening mechanisms.
For instance, in Section~\ref{sec: value of additional data}, the
only bundles offered for sale in the data are $(1,1)$ and $(1,0)$.
The optimal vertical mechanism sells three units of the first good
for every unit of the second.

\citet{GonczarowskiWeinberg2021} ask how many observations of agents'
valuations suffice to learn, with high probability, a mechanism whose
expected revenue is within $\varepsilon$ of the optimum under the
true distribution of valuations. While we allow for but do not require
finite-sample uncertainty about the true distribution of choices from
each menu, our emphasis in all cases remains on the partial identification
of the population's preferences from choices on finitely many menus
under unknown information.

\paragraph{Screening with moment restrictions}

\citet*{HuangEtAl2025} study a one-good screening problem in which
the principal knows the first $N$ moments of the agent's valuation
and has a concave payoff function. In their Corollary~1, the authors
show that on the support of the adversarial distribution the principal's
payoff under an optimal mechanism is a polynomial of degree at most
$N$ in the agent's valuation.

In a numerical exercise in Section~6.2 of their paper, the authors
estimate these moments from a sample of valuations.\looseness=-1\relax{}
We instead derive restrictions on mean valuations from choices made
under unknown information. As we show in Proposition~\ref{Prop: M to G},
these restrictions exhaust the implications of the data for the distribution
of the agent's posterior mean valuations.

\citet*[Proposition 4.4]{CarrascoEtAl2015} show that full bundling
and separate selling are both optimal when goods are costless, valuations
lie in $[0,1]$, and each good has the same known mean. Here, the
set of mean valuation vectors consistent with the data need not be
rectangular, and the principal need not know nontrivial bounds on
the mean valuation of any particular good even when the data are informative.
For instance, in Section~\ref{sec: introduction} the mean valuation
of either good might be zero. The sum of the two means, however, must
be at least $4$.

\citet*{CarrascoEtAl2019} study nonlinear pricing for one good when
valuations have bounded support and the principal knows their mean.
In their model, the principal's payoff conditional on participation
is affine in the agent's type, just as ours is affine in the agent's
posterior mean valuations under the optimal vertical mechanism.

\citet*{GaoEtAl2025} study the sale of one good when the principal
knows the mean valuation and an upper bound on its variance. In their
model, the agent bears the cost $c(q)$ of consuming quantity $q$,
so that a payment of $t$ corresponds to a price of $t+c(q)$ in ours.
Consider the case in which costs are power functions and the variance
bound is sufficiently loose. With this change of variables, their
Theorems 3 and 4 yield the same optimal prices and adversarial distribution
we obtain for a single good with known mean valuation.

For any given bundle of goods, the problem of pricing different quantities
of that bundle is itself a one-dimensional screening problem. Solving
this problem for every bundle would still leave open whether the principal
does strictly better by offering the goods in different proportions
on the same menu. In Theorem~\ref{Theorem: optimal mechanism}, we
show that she does not.

\section{\label{sec: conclusions}Conclusions}

This paper studies a data-driven multidimensional screening problem
in which information about valuations may vary arbitrarily across
menus. The choice data impose only first-moment restrictions on the
distribution of the agent's posterior mean valuations. We construct
a robustly optimal vertical mechanism that sells a single bundle in
variable quantities and show that every optimal mechanism contains
it. Further, we characterize all optimal mechanisms and determine
when additional purchase data strictly increase the principal's profit
guarantee.

Our purpose is twofold. First, we provide a simple solution to a family
of broadly applicable multidimensional screening problems whose Bayesian
counterparts are difficult to solve. Second, we demonstrate a fruitful
approach to operationalizing the theory of mechanism design. We imagine
extensions of our analysis to different or broader classes of agent
preferences, applications tailored to particular multidimensional
screening environments, and adaptations of the approach to other types
of mechanism design problems.

\setlength{\bibsep}{3.5pt plus 1pt minus 1pt}

\appendix

\section{\label{app: optimal menu proofs}Proofs}

\subsection{\label{app: proof rationalizability}Proposition \ref{Prop: M to G}}
\begin{proof}
We proceed in three parts.

\paragraph{Necessity}

Suppose $F\in\mathcal{F}$ rationalizes the data via information structures
$(S_{i},\pi_{i})$ and choice rules $\rho_{i}$. Let $G_{i}$ be the
posterior mean distribution induced by $F$ and $(S_{i},\pi_{i})$,
and let $h\in\mathcal{C}$ be the resulting share array in \eqref{eq: consistency}.
For each $i$ and $a\in M_{i}$, write
\[
\mu_{i}(a)\equiv\frac{1}{h_{i}(a)}\int_{\mathbb{R}_{+}^{d}}\mu\rho_{i}(a\mid\mu)\D G_{i}(\mu)
\]
for the average posterior mean among decision makers who choose $a$.
By \eqref{display: optimality}, each decision maker who chose $a$
from $M_{i}$ weakly preferred it to every other alternative in $M_{i}$.
Averaging these inequalities over the decision makers who chose $a$
yields \eqref{eq: rationalizing posterior optimality}. By Bayes plausibility,
\eqref{eq: rationalizing common means} holds at the mean $m$ of
$F$. Likewise, every posterior mean distribution $G$ induced by
$F$ and an information structure $(S,\pi)$ has mean $m\in\mathcal{M}$.

\paragraph*{Sufficiency}

Suppose $h\in\mathcal{C}$, $m\in\mathbb{R}_{+}^{d}$ and $\mu_{i}:M_{i}\to\mathbb{R}_{+}^{d}$
satisfy \eqref{eq: rationalizing posterior optimality} and \eqref{eq: rationalizing common means}
for each $i$. Let $G$ be any distribution in $\Delta(\mathbb{R}_{+}^{d})$
with mean $m$. Under the common prior and information structures
we construct, message $a_{i}$ induces posterior mean $\mu_{i}(a_{i})$
for the decision maker choosing from $M_{i}$, and message $\mu$
induces posterior mean $\mu$ for the agent.

Write $S_{i}\equiv M_{i}$ and $S\equiv\mathbb{R}_{+}^{d}$. Define
$P$ as the joint distribution of valuations $\theta$ and messages
$(\mu,a_{1},\ldots,a_{n})$ with message marginal 
\[
P_{-\theta}\equiv G\otimes h_{1}\otimes\cdots\otimes h_{n}
\]
and, conditional on message $(\mu,a_{1},\ldots,a_{n})$, deterministic
valuation $\theta$ satisfying 
\[
\theta_{j}\equiv\begin{cases}
{\displaystyle \mu_{j}\prod_{i=1}^{n}\frac{(\mu_{i}(a_{i}))_{j}}{m_{j}},} & m_{j}>0,\\[4pt]
0, & m_{j}=0.
\end{cases}
\]
Define value distribution $F\equiv P_{\theta}$ and probability kernels
$\pi_{i}(\cdot\mid\theta)\equiv P(a_{i}\in\cdot\mid\theta),$ $\pi(\cdot\mid\theta)\equiv P(\mu\in\cdot\mid\theta)$.
Fix $j$ with $m_{j}>0$. By \eqref{eq: rationalizing common means},
each ratio in the product defining $\theta_{j}$ has mean one. Since
the messages are independent under $P$, conditional on $a_{i}$ the
mean of $\theta_{j}$ is $m_{j}$ times the $i$th ratio, and conditional
on $\mu$ it is $\mu_{j}$. If $m_{j}=0$, nonnegativity implies that
$\mu_{j}$ and $(\mu_{i}(a_{i}))_{j}$ are zero almost surely. For
each $i$, each $a_{i}\in S_{i}$, and $G$-almost every $\mu$,
\begin{align}
\int_{\mathbb{R}_{+}^{d}}\theta\D F(\theta) & =m,\label{eq: rationalizing prior mean}\\
\int_{\mathbb{R}_{+}^{d}}\theta\D F_{\pi_{i}}(\theta\mid a_{i}) & =\mu_{i}(a_{i}),\label{eq: rationalizing historical means}\\
\int_{\mathbb{R}_{+}^{d}}\theta\D F_{\pi}(\theta\mid\mu) & =\mu.\label{eq: rationalizing novel means}
\end{align}

For each $i$ and each realized posterior mean $\mu$, let $\rho_{i}(\cdot\mid\mu)$
be the conditional distribution of $a_{i}$ under $h_{i}$ given $\mu_{i}(a_{i})=\mu$.
At every other mean, choose the first member of $\mathcal{B}(M_{i}\mid\mu)$
in a fixed ordering of $M_{i}$. By \eqref{eq: rationalizing posterior optimality},
$\rho_{i}$ satisfies \eqref{display: optimality}. Because $P_{a_{i}}=h_{i}$
by definition, \eqref{eq: rationalizing historical means} implies
that information structure $(S_{i},\pi_{i})$ and choice rule $\rho_{i}$
rationalize $h_{i}$ under $F$. Since $h\in\mathcal{C}$ and \eqref{eq: rationalizing prior mean}
implies that $F$ has mean $m$, we have $F\in\mathcal{F}$ and $m\in\mathcal{M}$.
Finally, $P_{\mu}=G$ and \eqref{eq: rationalizing novel means} imply
that $F$ and $(S,\pi)$ induce $G$, so $G\in\mathcal{G}$.

\paragraph*{Convexity and closure properties}

It remains to show that $\mathcal{M}$ is closed, convex, and upward
closed and $\mathcal{G}$ is convex. Write $x_{i}(q,t)\equiv h_{i}(q,t)\mu_{i}(q,t)$.
Because every $h\in\mathcal{C}$ has full support, \eqref{eq: rationalizing posterior optimality}
and \eqref{eq: rationalizing common means} are equivalent to the
linear constraints in $(h,x,m)$
\begin{equation}
x_{i}(q,t)\geq0,\qquad x_{i}(q,t)\cdot(q-q')\geq h_{i}(q,t)(t-t'),\qquad\sum_{(q,t)\in M_{i}}x_{i}(q,t)=m,\label{eq: weighted mean constraints}
\end{equation}
where the inequalities hold for each $i$ and each $(q,t),(q',t')\in M_{i}$.
For each $z\geq0$, the projections of \eqref{eq: weighted mean constraints}
onto $(h,m)$ and $(h,z\cdot m)$ are polyhedra. Since $\mathcal{C}$
is compact and convex, both $\mathcal{M}$ and $\{z\cdot m\mid m\in\mathcal{M}\}$
are closed and convex. Suppose $(h,x,m)$ is feasible and $y\geq0$.
To increase the mean, we choose in each menu $M_{i}$ an alternative
$(q,t)$ maximizing $y\cdot q$ and add $y$ to $x_{i}(q,t)$. The
inequalities are preserved because $y\cdot(q-q')\geq0$ for every
$(q',t')\in M_{i}$, and each sum now equals $m+y$. Any mixture of
two distributions in $\mathcal{G}$ has mean in $\mathcal{M}$ and
therefore also belongs to $\mathcal{G}$. This completes the proof.
\end{proof}

\paragraph*{Full-support rationalizability}

Under full support, the data are rationalizable if and only if every
alternative in every menu is optimal at some nonnegative valuation.
Necessity follows from \eqref{eq: rationalizing posterior optimality}.
For sufficiency, choose one such valuation for each alternative and
average within each menu at any full-support array of shares $h$.
The upward-closure argument in the proof of Proposition \ref{Prop: M to G}
shows that increasing the valuation assigned to at most one alternative
per menu is sufficient to attain the coordinatewise maximum of these
averages. The resulting common mean satisfies \eqref{eq: rationalizing common means},
so $h$ is rationalizable.

\subsection{\label{app: proof adversarial distribution}Lemma \ref{Lemma: adversarial payoff bound}}
\begin{proof}
We proceed in three parts. First, we establish the relevant properties
of $K$ and verify that $G(\lambda)$ has mean $\nabla K(\lambda)$.
Second, we establish \eqref{eq: adversarial payoff bound} even if
the agent resolves every indifference in the principal’s favor. Third,
we characterize the mechanisms for which equality holds in \eqref{eq: adversarial payoff bound}
under our tie-breaking convention.

\paragraph{Part 1.}

For each coordinate vector $e_{i}$, $0\leq\partial_{i}c(q)\leq c(q+e_{i})$.
By \eqref{Display: growth}, on any bounded set of $\lambda$ the
integrand $e^{-\xi}c(\xi\lambda)$ in \eqref{eq: averaged ray cost}
and its partial derivatives with respect to $\lambda$ are bounded
in absolute value by a constant times $(1+\xi)e^{-\xi/2}$. Accordingly,
$K$ is finite and continuously differentiable. By the strict convexity
of $c$, $K$ is strictly convex, and Jensen’s inequality implies
$K(\lambda)\geq c(\lambda)$, so $K$ is superlinear. Finally, by~\eqref{eq: posterior mean lambda}
and Fubini’s theorem,
\[
\int_{0}^{\infty}e^{-\xi}\mu(\xi\mid\lambda)\D\xi=\int_{0}^{\infty}se^{-s}\nabla c(s\lambda)\D s=\nabla K(\lambda).
\]

\paragraph{Part 2.}

Fix $\lambda\geq0$ and a mechanism $\Gamma$. Write $\ell\equiv\sup_{(q,t)\in\Gamma}\{c(q)-t\}$
for the loss bound and $\mathcal{B}_{\xi}\equiv\mathcal{B}(\Gamma\mid\mu(\xi\mid\lambda))$
for the set of solutions to the agent’s problem at index~$\xi$.
The agent's maximized utility is
\[
V(\xi)\equiv\max_{(q,t)\in\Gamma}\{\mu(\xi\mid\lambda)\cdot q-t\}.
\]

For $s\geq0$, define the gap between cost and its supporting plane
at $s\lambda$ by
\[
D_{s}(q)\equiv c(q)-c(s\lambda)-\nabla c(s\lambda)\cdot(q-s\lambda)\geq0.
\]
We have $\nabla c(s\lambda)\cdot q-c(q)=D_{s}(0)-D_{s}(q)$, and convexity
at $s\lambda$ implies $0\leq D_{s}(0)\leq c(2s\lambda)$. By \eqref{eq: posterior mean lambda}
and the loss bound,
\[
0\leq e^{-\xi}V(\xi)\leq\ell e^{-\xi}+\int_{\xi}^{\infty}e^{-s}D_{s}(0)\D s\to0,
\]
where convergence follows from \eqref{Display: growth}.

By \eqref{eq: posterior mean lambda}, $\partial_{\xi}\mu(\xi\mid\lambda)=\mu(\xi\mid\lambda)-\nabla c(\xi\lambda)$.
On any bounded interval of indices, \eqref{display: bounded losses}
and superlinearity of $c$ uniformly bound the optimal allocations.
$V$ is therefore locally Lipschitz. At each $\xi>0$ at which $V$
is differentiable, every $(q,t)\in\mathcal{B}_{\xi}$ satisfies $V'(\xi)=\partial_{\xi}\mu(\xi\mid\lambda)\cdot q$,
since $V(s)-\mu(s\mid\lambda)\cdot q+t$ attains its minimum at $s=\xi$.
It~follows that
\[
\frac{\D}{\D\xi}\bigl[e^{-\xi}V(\xi)\bigr]=e^{-\xi}\bigl[t-c(q)+D_{\xi}(q)-D_{\xi}(0)\bigr].
\]

In particular, $t-c(q)+D_{\xi}(q)$ is constant on $\mathcal{B}_{\xi}$
for almost every $\xi$. Its maximum is measurable by the measurable
maximum theorem and bounded below by $-\ell$. Integrating and using
\eqref{eq: averaged ray cost} yields
\begin{equation}
\int_{0}^{\infty}e^{-\xi}\max_{(q,t)\in\mathcal{B}_{\xi}}\bigl[t-c(q)+D_{\xi}(q)\bigr]\D\xi=\lambda\cdot\nabla K(\lambda)-K(\lambda)-V(0).\label{eq: augmented profit bound}
\end{equation}
Since $V(0)$ and $D_{\xi}(q)$ are nonnegative, \eqref{eq: adversarial payoff bound}
holds even if the agent resolves every indifference in the principal's
favor.

\paragraph{Part 3.}

Suppose equality holds in \eqref{eq: adversarial payoff bound}. By
\eqref{eq: augmented profit bound}, $V(0)=0$ and, for almost every
$\xi$, the maximum in \eqref{eq: augmented profit bound} coincides
with the minimum of $t-c(q)$ over $\mathcal{B}_{\xi}$. At each such
index, every $(q,t)\in\mathcal{B}_{\xi}$ satisfies $D_{\xi}(q)=0$,
which by strict convexity implies $q=\xi\lambda$.

By the envelope condition in Part 2, $V'(\xi)=\xi\partial_{\xi}\mu(\xi\mid\lambda)\cdot\lambda$
almost everywhere. Integrating by parts and using \eqref{eq: ray payment}
yields the payment
\[
t=\xi\mu(\xi\mid\lambda)\cdot\lambda-V(\xi)=\int_{0}^{\xi}\mu(s\mid\lambda)\cdot\lambda\D s=t(\xi;\lambda).
\]

Conversely, under the stated choice condition, $V(0)=0$ by continuity
and the maximum in \eqref{eq: augmented profit bound} coincides with
the principal's payoff almost everywhere. Hence \eqref{eq: adversarial payoff bound}
holds with equality.
\end{proof}

\subsection{\label{app: proof principal mechanism}Lemma \ref{Lemma: principal mechanism}}
\begin{proof}
For $\lambda=0$, $\Gamma(0)=\{(0,0)\}$ and both payoff identities
follow from $K(0)=0$. For $\lambda\ne0$, we write \eqref{eq: principal bundle price}
as
\[
t(\xi;\lambda)+K(\lambda)=e^{\xi}\int_{\xi}^{\infty}e^{-s}c(s\lambda)\D s.
\]
Differentiating with respect to $\xi$ and using \eqref{eq: ray payment}
yields
\begin{equation}
\partial_{\xi}t(\xi;\lambda)=\mu(\xi\mid\lambda)\cdot\lambda=t(\xi;\lambda)+K(\lambda)-c(\xi\lambda).\label{eq: principal margin}
\end{equation}
By \eqref{eq: posterior mean lambda}, the marginal payment is a weighted
average of marginal costs at quantities $\xi+r$ of the bundle. Since
the weights $e^{-r}$ are independent of $\xi$, strict convexity
and superlinearity of $c$ imply that the marginal payment is strictly
increasing and unbounded in $\xi$. At $\xi=0$ it equals $K(\lambda)$,
so the principal’s profit $t(\xi;\lambda)-c(\xi\lambda)=\partial_{\xi}t(\xi;\lambda)-K(\lambda)$
is nonnegative and the loss bound holds. Further, $\Gamma(\lambda)$
is closed because $\lambda\ne0$ and $t(\cdot;\lambda)$ is continuous.
It contains the outside option because $t(0;\lambda)=0$. Hence $\Gamma(\lambda)$
is a mechanism.

The agent chooses $\xi\geq0$ to maximize $\xi\mu\cdot\lambda-t(\xi;\lambda)$.
The unique choice is $\xi=0$ if $\mu\cdot\lambda\leq K(\lambda)$
and otherwise is the solution to $\partial_{\xi}t(\xi;\lambda)=\mu\cdot\lambda$.
By \eqref{eq: principal margin}, the principal's profit is $\max\{0,\mu\cdot\lambda-K(\lambda)\}$.
Integrating with respect to $G$ establishes \eqref{eq: principal payoff}.
An agent with posterior mean $\mu(s\mid\lambda)$ purchases $s$ units
of the bundle and pays $t(s;\lambda)$. By Lemma \ref{Lemma: adversarial payoff bound},
equality holds in \eqref{eq: adversarial payoff bound}.
\end{proof}
For each $m\in\mathcal{M}$, any rationalizing value distribution
with mean $m$ and an uninformative information structure induce $\delta_{m}$.
At $\delta_{m}$, Jensen's inequality applied to \eqref{eq: principal payoff}
holds with equality. For any bundle $z\geq0$, the set $\{z\cdot m\mid m\in\mathcal{M}\}$
is nonempty, bounded below by zero, and closed by the proof of Proposition
\ref{Prop: M to G}. Accordingly, the minimum over $m$ in Section
\ref{subsec: optimal mechanism solution} is attained.

\subsection{\label{app: proof optimal mechanism}Theorem \ref{Theorem: optimal mechanism}}
\begin{proof}
The objective in \eqref{Display: finite dim} is continuous, affine
in $m$, and concave in $z$. For any fixed $z$ that is strictly
positive in every coordinate, the objective tends to $+\infty$ as
$\lVert m\rVert\to\infty$ in $\mathcal{M}$, and for any fixed $m\in\mathcal{M}$,
it tends to $-\infty$ as $\lVert z\rVert\to\infty$ by superlinearity
of $K$. \citet[Proposition 5.5.7(4)]{Bertsekas2009} yields a saddle
point $(z^{*},m)$.

Write $m^{*}\equiv\nabla K(z^{*})$. The first-order conditions for
$z^{*}$ imply that $m_{i}^{*}\geq m_{i}$ for each $i$, with equality
whenever $z_{i}^{*}>0$. By upward closure, $m^{*}\in\mathcal{M}$,
and since $z^{*}\cdot m^{*}=z^{*}\cdot m$, $m^{*}$ also minimizes
$z^{*}\cdot m$ over $\mathcal{M}$. For every $z\geq0$ distinct
from $z^{*}$, strict convexity of $K$ implies
\[
\min_{m\in\mathcal{M}}\{z\cdot m-K(z)\}\leq z\cdot m^{*}-K(z)<z^{*}\cdot m^{*}-K(z^{*}).
\]
Accordingly, $(z^{*},m^{*})$ is a saddle point of \eqref{Display: finite dim}
and $z^{*}$ is the unique optimal bundle.

By Lemma \ref{Lemma: adversarial payoff bound}, $G(z^{*})$ has mean
$m^{*}$, so Proposition \ref{Prop: M to G} implies that $G(z^{*})\in\mathcal{G}$.
Since $m^{*}$ minimizes $z^{*}\cdot m$ over $\mathcal{M}$, \eqref{eq: adversarial payoff bound}
and \eqref{eq: principal payoff} imply that for every mechanism $\Gamma$
and every $G\in\mathcal{G}$,
\[
\Pi(\Gamma\mid G(z^{*}))\leq z^{*}\cdot m^{*}-K(z^{*})\leq\Pi(\Gamma(z^{*})\mid G).
\]
$(\Gamma(z^{*}),G(z^{*}))$ is therefore a saddle point of \eqref{eq: principal problem}.
Further, every optimal mechanism attains the bound in \eqref{eq: adversarial payoff bound}
under $G(z^{*})$ and hence contains $\Gamma(z^{*})$ by the argument
in Section \ref{subsec: optimal mechanism solution}.
\end{proof}

\subsection{\label{app: proof all optimal mechanisms}Theorem \ref{thm: all optimal mechanisms}}
\begin{proof}
Suppose $\Gamma$ is optimal. To establish \eqref{eq: optimal choice profit}
at an arbitrary posterior mean $\mu$, we assign probability $\varepsilon\in(0,1)$
to $\mu$ and the remaining probability to $G(w_{\varepsilon})$,
where 
\[
w_{\varepsilon}\equiv\arg\max_{w\geq0}\big\{ w\cdot(m^{*}-\varepsilon\mu)-(1-\varepsilon)K(w)\big\}.
\]
 By the first-order conditions and Lemma \ref{Lemma: adversarial payoff bound},
the mean $\varepsilon\mu+(1-\varepsilon)\nabla K(w_{\varepsilon})$
of this distribution is at least $m^{*}$ coordinatewise, with equality
in every coordinate where $w_{\varepsilon}$ is positive. Since $\mathcal{M}$
is upward closed, the distribution is feasible.

Since $z^{*}$ maximizes $w\cdot m^{*}-K(w)$ and $\Gamma$ is optimal,
\eqref{eq: adversarial payoff bound} and the first-order conditions
for $w_{\varepsilon}$ imply
\begin{align*}
w_{\varepsilon}\cdot m^{*}-K(w_{\varepsilon}) & \leq z^{*}\cdot m^{*}-K(z^{*})\\
 & \leq\varepsilon\Pi(\Gamma\mid\mu)+w_{\varepsilon}\cdot(m^{*}-\varepsilon\mu)-(1-\varepsilon)K(w_{\varepsilon}).
\end{align*}
Rearranging yields $\Pi(\Gamma\mid\mu)\geq w_{\varepsilon}\cdot\mu-K(w_{\varepsilon})$.
As $\varepsilon\downarrow0$, superlinearity of $K$ bounds the maximizers
$w_{\varepsilon}$, and every limit point maximizes $w\cdot m^{*}-K(w)$.
Since $z^{*}$ is the unique maximizer, $w_{\varepsilon}\to z^{*}$
and \eqref{eq: optimal choice profit} follows.

Conversely, if \eqref{eq: optimal choice profit} holds, then under
every feasible distribution with mean $m$ the principal earns an
expected profit of at least $m\cdot z^{*}-K(z^{*})\geq m^{*}\cdot z^{*}-K(z^{*})$,
the optimal guarantee.
\end{proof}

\subsection{\label{app: sharp price bound}Corollary \ref{cor: prices for all bundles}}
\begin{proof}
The price function $T$ is continuous by \eqref{Display: growth},
and $T(0)=0$. Monotonicity of $c$ implies both $T(q)\geq0$ and
$T(q)\geq c(q)-K(z^{*})$, so offering every bundle at price $T(q)$
defines a mechanism. Changing the variable of integration in \eqref{eq: prices for all bundles}
yields 
\begin{equation}
\left.\frac{\D}{\D h}T(q+hz^{*})\right|_{h=0^{+}}=T(q)-c(q)+K(z^{*}).\label{eq: price margin for all bundles}
\end{equation}
 If the agent chooses $q$ at $\mu$, he weakly prefers it to $q+hz^{*}$
for every $h>0$. Hence $\mu\cdot z^{*}$ is at most the derivative
in \eqref{eq: price margin for all bundles}, so optimality follows
from Theorem \ref{thm: all optimal mechanisms}.

Suppose $\Gamma$ is optimal and $(q,t)\in\Gamma$. For $\xi\geq0$,
write
\[
Q_{\xi}\equiv q+\xi z^{*},\qquad\mu_{\xi}\equiv e^{\xi}\int_{\xi}^{\infty}e^{-s}\nabla c(Q_{s})\D s.
\]
Let $V(\xi)$ denote the agent's payoff under $\Gamma$ at posterior
mean $\mu_{\xi}$. At price $P(\xi)\equiv\mu_{\xi}\cdot Q_{\xi}-V(\xi)$,
the agent is indifferent between purchasing $Q_{\xi}$ and choosing
his preferred alternative in $\Gamma$. In particular, $t\geq P(0)$.

By the argument in Part 2 of the proof of Lemma \ref{Lemma: adversarial payoff bound},
with $Q_{s}$ in place of $s\lambda$, $V$ is locally Lipschitz and
$e^{-\xi}V(\xi)\to0$. For almost every $\xi$ and every $(a,p)\in\mathcal{B}(\Gamma\mid\mu_{\xi})$,
$V'(\xi)=\mu_{\xi}'\cdot a$. Since $\mu_{\xi}'=\mu_{\xi}-\nabla c(Q_{\xi})$,
\eqref{eq: optimal choice profit} and convexity of $c$ imply
\begin{align*}
P(\xi)-P'(\xi) & =p-\mu_{\xi}\cdot z^{*}-\nabla c(Q_{\xi})\cdot(a-Q_{\xi})\\
 & \geq c(Q_{\xi})-K(z^{*}).
\end{align*}
Since $P(\xi)\geq-V(\xi)$, integrating against $e^{-\xi}$ yields
\[
t\geq P(0)\geq\int_{0}^{\infty}e^{-\xi}[c(Q_{\xi})-K(z^{*})]\D\xi=T(q).
\]
 Among optimal mechanisms, the agent obtains his highest payoff when
the principal offers every bundle $q$ at price $T(q)$. He obtains
his lowest payoff under $\Gamma(z^{*})$ because every optimal mechanism
contains $\Gamma(z^{*})$.
\end{proof}

\subsection{\label{app: proof separate selling}Proposition \ref{prop: optimal separate selling}}
\begin{lem}
\label{Lemma: separate sufficiency}If $J^{*}\ne\varnothing$ and
\eqref{eq: separate cost condition} holds, then $\Gamma^{\mathrm{sep}}(z^{*})$
is an optimal mechanism. 
\end{lem}
\begin{proof}
We first show that for each $i\in J^{*}$, $c_{i}(\cdot;z^{*})$ satisfies
the assumptions on costs in Section \ref{Section model}. For $\xi,u\geq0$,
write $a\equiv\xi z_{i}^{*}$. By \eqref{eq: separate cost condition},
\eqref{eq: separate ray identity}, and convexity of $c$, we have
\begin{equation}
c_{i}(u;z^{*})-c_{i}(a;z^{*})\ge c(u,\xi z_{-i}^{*})-c(\xi z^{*})\ge\partial_{i}c(\xi z^{*})(u-a)=c_{i}'(a;z^{*})(u-a).\label{eq: reference cost convexity}
\end{equation}
The equality in \eqref{eq: reference cost convexity} follows from
\eqref{eq: separate reference marginal costs}, and the second inequality
is strict for $u\ne a$, so $c_{i}(\cdot;z^{*})$ is strictly convex.
By \eqref{eq: separate reference costs}, it is finite and continuously
differentiable, with $c_{i}(0;z^{*})=0$ and $c_{i}'\geq0$. Further,
\[
c(ue_{i})\le c_{i}(u;z^{*})\le c((u/z_{i}^{*})z^{*}),
\]
where the first inequality follows from \eqref{eq: separate cost condition}
on the $i$th axis and the second follows from~\eqref{eq: separate ray identity}
and nonnegativity of the other one-good costs. $c_{i}$ therefore
inherits superlinearity and subexponential upper growth from $c$.

By \eqref{eq: principal bundle price}, each menu in \eqref{eq: explicit optimal separate menus}
is the vertical mechanism for the one-good cost $c_{i}(\cdot;z^{*})$
and bundle $z_{i}^{*}$. As shown in the proof of Lemma \ref{Lemma: principal mechanism},
the prices are continuous, vanish at zero and cover the corresponding
one-good costs. By \eqref{eq: separate cost condition}, their sum
covers $c(q)$, so $\Gamma^{\mathrm{sep}}(z^{*})$ is a mechanism.

Fix a posterior mean $\mu$ and any $(q,t)\in\mathcal{B}(\Gamma^{\mathrm{sep}}(z^{*})\mid\mu)$.
Write $t_{i}$ for the price of $q_{i}$ under $\Gamma_{i}(z^{*})$.
Since the agent's payoff is additive, each $(q_{i},t_{i})$ is optimal
on the corresponding menu. By \eqref{eq: separate cost condition}
and Lemma \ref{Lemma: principal mechanism},
\begin{align*}
t-c(q) & \geq\sum_{i\in J^{*}}[t_{i}-c_{i}(q_{i};z^{*})]\\
 & \geq\mu\cdot z^{*}-\int_{0}^{\infty}e^{-\xi}\sum_{i\in J^{*}}c_{i}(\xi z_{i}^{*};z^{*})\D\xi\\
 & =\mu\cdot z^{*}-K(z^{*}),
\end{align*}
where the equality follows from \eqref{eq: separate ray identity}
and \eqref{eq: averaged ray cost}. Hence $\Gamma^{\mathrm{sep}}(z^{*})$
satisfies \eqref{eq: optimal choice profit} and is optimal by Theorem
\ref{thm: all optimal mechanisms}.
\end{proof}
\begin{lem}
\label{Lemma: separate necessity}If $J^{*}\ne\varnothing$ and an
optimal separate mechanism exists, then \eqref{eq: separate cost condition}
holds and every optimal separate mechanism contains $\Gamma^{\mathrm{sep}}(z^{*})$. 
\end{lem}
\begin{proof}
Suppose a separate mechanism $\Gamma\equiv\bigoplus_{i}\Gamma_{i}$
is optimal. By Theorem \ref{Theorem: optimal mechanism}, $\Gamma$
contains $\Gamma(z^{*})$ and attains the bound in \eqref{eq: adversarial payoff bound}
under $G(z^{*})$. By Lemma \ref{Lemma: adversarial payoff bound},
\[
(\xi z^{*},t(\xi;z^{*}))\in\mathcal{B}(\Gamma\mid\mu(\xi\mid z^{*}))
\]
for almost every $\xi\geq0$ and hence by continuity for every $\xi\geq0$.

For each $i\in J^{*}$, write $\mu_{i}^{*}(\xi)\equiv\mu_{i}(\xi\mid z^{*})$
and let $p_{i}(q_{i})$ denote the lowest price at which $\Gamma_{i}$
offers $q_{i}$ units of good $i$. Since $\Gamma$ is separate, it
is optimal for the agent to purchase $\xi z_{i}^{*}$ units at price
$p_{i}(\xi z_{i}^{*})$ at posterior mean $\mu_{i}^{*}(\xi)$. For
$0\leq\xi<\eta$, the one-good incentive constraints imply
\begin{equation}
z_{i}^{*}\mu_{i}^{*}(\xi)\leq\frac{p_{i}(\eta z_{i}^{*})-p_{i}(\xi z_{i}^{*})}{\eta-\xi}\leq z_{i}^{*}\mu_{i}^{*}(\eta).\label{eq: component incentive bounds}
\end{equation}
Since $\mu_{i}^{*}$ is continuous and $p_{i}(0)=0$, \eqref{eq: component incentive bounds}
implies
\begin{equation}
p_{i}(\xi z_{i}^{*})=z_{i}^{*}\int_{0}^{\xi}\mu_{i}^{*}(s)\D s.\label{eq: separate coordinate payment}
\end{equation}
Substituting \eqref{eq: posterior mean lambda} into \eqref{eq: separate coordinate payment}
and integrating \eqref{eq: separate reference marginal costs} recovers
the price in \eqref{eq: explicit optimal separate menus}. Since the
menu for each inactive good contains $(0,0)$, we have $\Gamma^{\mathrm{sep}}(z^{*})\subset\Gamma$.

Fix any $q\geq0$ with $q_{i}=0$ for $i\notin J^{*}$. For $i\in J^{*}$,
let $\mu_{i}\equiv\mu_{i}^{*}(q_{i}/z_{i}^{*})$ and set $\mu_{i}=0$
otherwise. At $\mu$, it is optimal for the agent to purchase $q$
at price $\sum_{i\in J^{*}}p_{i}(q_{i})$. By \eqref{eq: separate coordinate payment},
\begin{align*}
\mu\cdot z^{*} & =\left.\frac{\D}{\D h}\sum_{i\in J^{*}}p_{i}(q_{i}+hz_{i}^{*})\right|_{h=0^{+}}\\
 & =\sum_{i\in J^{*}}[p_{i}(q_{i})-c_{i}(q_{i};z^{*})]+K(z^{*}),
\end{align*}
where the second equality follows from \eqref{eq: separate ray identity}
and \eqref{eq: explicit optimal separate menus} by the same change
of variables as in \eqref{eq: price margin for all bundles}. For
this purchase, \eqref{eq: optimal choice profit} reduces to \eqref{eq: separate cost condition}.
\end{proof}
\begin{proof}[Proof of Proposition \ref{prop: optimal separate selling}]
If $J^{*}$ is empty, then \eqref{eq: separate cost condition} holds
because $c(0)=0$, and Theorem~\ref{Theorem: optimal mechanism}
implies the separate selling mechanism $\Gamma^{\mathrm{sep}}(z^{*})=\Gamma(z^{*})=\{(0,0)\}$
is optimal. Every separate mechanism contains the outside option.
If $J^{*}$ is nonempty, the result follows from Lemmas \ref{Lemma: separate sufficiency}
and \ref{Lemma: separate necessity}.
\end{proof}

\subsection{\label{app: proof increasing differences}Proposition \ref{prop: separate increasing differences}}
\begin{proof}
We first show that \eqref{eq: separate cost condition} holds at every
composition when $c$ has pairwise increasing differences. We then
show that, when $d=2$, optimality of separate selling for every finite
historical dataset requires increasing differences.

\paragraph{Part 1.}

Suppose $c$ has pairwise increasing differences. Fix $z\geq0$ and
$q\geq0$ with $q_{i}=0$ whenever $z_{i}=0$. Consider producing
$q$ along the path $w_{i}(t)\equiv\min\{tz_{i},q_{i}\}$ for $t\geq0$.
Whenever $tz_{i}<q_{i}$, we have $w_{i}(t)=tz_{i}$ and $w_{j}(t)\leq tz_{j}$
for every $j\ne i$, so pairwise increasing differences imply $\partial_{i}c(w(t))\leq\partial_{i}c(tz)$.
Since $c(0)=0$,
\begin{align*}
c(q) & =\sum_{i\in J(z)}\int_{0}^{q_{i}/z_{i}}z_{i}\partial_{i}c(w(t))\D t\\
 & \leq\sum_{i\in J(z)}\int_{0}^{q_{i}/z_{i}}z_{i}\partial_{i}c(tz)\D t\\
 & =\sum_{i\in J(z)}c_{i}(q_{i};z),
\end{align*}
where the last equality follows from \eqref{eq: separate reference costs}.
In particular, \eqref{eq: separate cost condition} holds at $z^{*}$,
so separate selling is optimal by Proposition \ref{prop: optimal separate selling}.
Additively separable costs have pairwise increasing differences because
each marginal cost depends only on its own quantity.

\paragraph{Part 2.}

Suppose $d=2$ and separate selling is optimal for every finite historical
dataset. For any $z>0$, we construct a dataset for which $z^{*}=z$.
Write $m\equiv\nabla K(z)$ and consider the single menu $\{(0,0),(z,2m\cdot z)\}$
from which half the decision makers purchase $z$. By Proposition
\ref{Prop: M to G}, every $m'\in\mathcal{M}$ satisfies $m'\cdot z\geq m\cdot z$.
The posterior means $2m$ at purchase and $0$ at nonpurchase rationalize
the data and average to $m$.

$m$ therefore minimizes $m'\cdot z$ over $\mathcal{M}$, while convexity
of $K$ implies that $z$ maximizes $w\cdot m-K(w)$ over $w\geq0$.
Accordingly, $(z,m)$ is a saddle point of \eqref{Display: finite dim}
and $z^{*}=z$ by Theorem \ref{Theorem: optimal mechanism}. Since
$z>0$ was arbitrary, Proposition \ref{prop: optimal separate selling}
implies that \eqref{eq: separate cost condition} holds at every strictly
positive composition.

To establish increasing differences, let $a,u>0$ and $x>1$. Applying
\eqref{eq: separate cost condition} to the purchases $(xa,u)$ and
$(a,xu)$ at composition $(a,u)$ and using \eqref{eq: separate ray identity}
yields
\begin{equation}
c(xa,u)+c(a,xu)\leq c(xa,xu)+c(a,u).\label{eq: increasing differences square}
\end{equation}
In logarithmic coordinates, \eqref{eq: increasing differences square}
is the increasing-differences inequality on every square. Summing
\eqref{eq: increasing differences square} over a rectangular array
of congruent squares leaves only the four corner terms. Since every
rectangle is a limit of rectangles of this form, the inequality extends
by continuity to every rectangle in the positive orthant and hence
to the closed orthant. Under continuous differentiability, these rectangle
inequalities are equivalent to $\partial_{1}c$ being nondecreasing
in $q_{2}$ and $\partial_{2}c$ being nondecreasing in $q_{1}$.
This proves necessity when $d=2$.
\end{proof}

\subsection{\label{Appendix: zero choice shares}Proposition \ref{prop:relax}}

To establish the characterization in Section \ref{sec:relax}, we
modify the proof of Proposition \ref{Prop: M to G} in Appendix \ref{app: proof rationalizability}
in two respects. In the necessity argument, we define $\mu_{i}(a)$
only for $a\in\operatorname{supp}h_{i}$. In the sufficiency argument,
we take $S_{i}\equiv\operatorname{supp}h_{i}$. Proposition \ref{Prop: M to G}(ii)
continues to hold.

With these modifications, $m\in\mathcal{M}$ if and only if there
exist $h\in\mathcal{C}$ and $x$ satisfying \eqref{eq: weighted mean constraints}
with $x_{i}(a)=0$ whenever $h_{i}(a)=0$. Since choice shares are
nonnegative, convex combinations preserve this restriction, so $\mathcal{M}$
is convex. If all arrays in $\mathcal{C}$ have the same support on
each menu, the restriction simply fixes the same entries of $x$ at
zero. The projection argument in Appendix \ref{app: proof rationalizability}
then implies that $\mathcal{M}$ is closed. This includes exact shares
with any support.

\paragraph{Attainment of the inner minimum}

\begingroup\widowpenalty=10000\relax{}For each $i$ and each $a\in M_{i}$
chosen with positive probability under some rationalization, select
one such rationalizing triple. By convexity, their average $(h^{0},x^{0},m^{0})$
rationalizes the data.

Consider \eqref{eq: weighted mean constraints} with $h\in\mathcal{C}$.
Whenever $h_{i}^{0}(a)=0$, impose $h_{i}(a)=0$ and $x_{i}(a)=0$.
Otherwise, allow $x_{i}(a)\ne0$ even if $h_{i}(a)=0$. The resulting
set of means contains $\mathcal{M}$ and is closed by the projection
argument in Appendix \ref{app: proof rationalizability}. Conversely,
any mixture of a feasible triple and $(h^{0},x^{0},m^{0})$ that assigns
positive weight to the latter rationalizes the data. Indeed, a zero
share in the mixture implies $h_{i}^{0}(a)=0$, in which case both
triples assign $x_{i}(a)=0$. The resulting set of means is therefore
$\overline{\mathcal{M}}$. For each $z\geq0$, the same projection
argument implies that $\{z\cdot m\mid m\in\overline{\mathcal{M}}\}$
is closed. Since these values are nonnegative, the inner minimum in
\eqref{Display: finite dim} over $\overline{\mathcal{M}}$ is attained.\par\endgroup

\paragraph{The optimal mechanism}

First, replacing $\mathcal{M}$ by $\overline{\mathcal{M}}$ preserves
the guarantee of every mechanism. For any $G$ with mean $m\in\overline{\mathcal{M}}$
and any $\varepsilon\in(0,1)$, the distribution
\begin{equation}
G_{\varepsilon}\equiv(1-\varepsilon)G+\varepsilon\delta_{m^{0}}\label{eq: feasible mixture}
\end{equation}
has mean $(1-\varepsilon)m+\varepsilon m^{0}\in\mathcal{M}$. By linearity,
$\Pi(\Gamma\mid G_{\varepsilon})=(1-\varepsilon)\Pi(\Gamma\mid G)+\varepsilon\Pi(\Gamma\mid m^{0})$.
By \eqref{display: bounded losses}, the principal’s payoff at $m^{0}$
is bounded below. Comparison with the outside option bounds it above
by $\max_{q\geq0}\{m^{0}\cdot q-c(q)\}$. Accordingly, $\Pi(\Gamma\mid G_{\varepsilon})\to\Pi(\Gamma\mid G)$,
and taking the infimum over $G$ establishes the claim.

Second, the first paragraph of the proof of Theorem \ref{Theorem: optimal mechanism}
establishes the existence of a saddle point $(z^{*},m^{*})$ of the
finite-dimensional problem \eqref{Display: finite dim} over $z\geq0$
and $m\in\overline{\mathcal{M}}$. The first-order conditions imply
$m_{i}^{*}\leq\partial_{i}K(z^{*})$, with equality whenever $z_{i}^{*}>0$.
The mean of $G(z^{*})$ therefore agrees with $m^{*}$ on every good
included in the optimal bundle. Scaling down the posterior mean valuations
of the remaining goods to obtain mean $m^{*}$ leaves the agent’s
willingness to pay for any quantity of the bundle unchanged. Define
the diagonal matrix $L$ and the distribution $G^{*}$ by
\begin{equation}
L_{ii}\equiv\begin{cases}
m_{i}^{*}/\partial_{i}K(z^{*}), & \partial_{i}K(z^{*})>0,\\
1, & \partial_{i}K(z^{*})=0,
\end{cases}\qquad G^{*}\equiv\operatorname{Law}\bigl(L\mu(\Xi\mid z^{*})\bigr).\label{eq: diagonal adversarial distribution}
\end{equation}
Then $Lz^{*}=z^{*}$ and $L\nabla K(z^{*})=m^{*}$, so $G^{*}$ has
mean $m^{*}$ by Lemma \ref{Lemma: adversarial payoff bound}.

\begingroup\displaywidowpenalty=10000\clubpenalty=10000\postdisplaypenalty=10000\relax{}To
bound expected profit under $G^{*}$, we repeat Parts 2 and 3 of the
proof of Lemma \ref{Lemma: adversarial payoff bound} with $\lambda=z^{*}$,
evaluating $V(\xi)$ and $\mathcal{B}_{\xi}$ at $L\mu(\xi\mid z^{*})$.
Since $L\mu\leq\mu$, the bound on $V$ continues to hold. By \eqref{eq: posterior mean lambda},
the envelope calculation adds the term
\[
\nabla c(\xi z^{*})\cdot(q-Lq)
\]
inside the maximum in \eqref{eq: augmented profit bound}. This term
is nonnegative and vanishes at $q=\xi z^{*}$. Even if the agent resolves
every indifference in the principal’s favor, her expected profit is
at most
\[
z^{*}\cdot\nabla K(z^{*})-K(z^{*})=z^{*}\cdot m^{*}-K(z^{*}).
\]

If $\Pi(\Gamma\mid G^{*})$ attains this bound, strict convexity of
$c$ again implies that, for almost every $\xi$, every optimal choice
allocates $\xi z^{*}$. Since $L\mu\cdot z^{*}=\mu\cdot z^{*}$, the
payment remains $t(\xi;z^{*})$.\par\endgroup

By Lemma \ref{Lemma: principal mechanism}, $\Gamma(z^{*})$ earns
$z^{*}\cdot m^{*}-K(z^{*})$ under $G^{*}$. It earns at least this
much under every distribution with mean in $\overline{\mathcal{M}}$,
since $m^{*}$ minimizes $m\cdot z^{*}$ there. Accordingly, $(\Gamma(z^{*}),G^{*})$
is a saddle point of the problem over $\overline{\mathcal{M}}$. Since
taking the closure preserves every mechanism’s guarantee, $\Gamma(z^{*})$
is optimal in the original problem with guarantee $z^{*}\cdot m^{*}-K(z^{*})$.
If $m^{*}\in\mathcal{M}$, then $G^{*}$ is feasible and $(\Gamma(z^{*}),G^{*})$
is a saddle point of \eqref{eq: principal problem}. In any case,
\eqref{eq: feasible mixture} with $G=G^{*}$ yields feasible distributions
under which every mechanism earns at most
\[
(1-\varepsilon)[z^{*}\cdot m^{*}-K(z^{*})]+\varepsilon\max_{q\geq0}\{m^{0}\cdot q-c(q)\}.
\]
Letting $\varepsilon\downarrow0$, we conclude that reversing the
order of the supremum and infimum in~\eqref{eq: principal problem}
leaves its value unchanged.

\paragraph{Other optimal mechanisms}

Every optimal $\Gamma$ attains the bound under $G^{*}$ in the problem
over $\overline{\mathcal{M}}$. Thus, $(\xi z^{*},t(\xi;z^{*}))\in\Gamma$
for almost every $\xi$. Continuity of $t(\cdot;z^{*})$ and closedness
of $\Gamma$ imply $\Gamma(z^{*})\subset\Gamma$.

The profit bound \eqref{eq: optimal choice profit} is sufficient
for optimality by integration, so the mechanism in Corollary \ref{cor: prices for all bundles}
remains optimal. For necessity, suppose a distribution with population
mean $m^{*}$ assigns positive probability $\varepsilon$ to a posterior
mean $\mu$. This requires $\mu_{i}=0$ whenever $m_{i}^{*}=0$. For
any such posterior mean and sufficiently small $\varepsilon>0$, the
remaining distribution must have mean $a_{\varepsilon}\equiv(m^{*}-\varepsilon\mu)/(1-\varepsilon)\geq0$.
Let $w_{\varepsilon}$ maximize $w\cdot a_{\varepsilon}-K(w)$ over
$w\geq0$. Applying \eqref{eq: diagonal adversarial distribution}
to $w_{\varepsilon}$ and $a_{\varepsilon}$ yields a distribution
with mean $a_{\varepsilon}$ under which every mechanism earns at
most $w_{\varepsilon}\cdot a_{\varepsilon}-K(w_{\varepsilon})$. The
mixture assigning probability $\varepsilon$ to $\mu$ and the remaining
probability to this distribution has mean $m^{*}$. Because passing
to $\overline{\mathcal{M}}$ preserves the guarantee, the argument
in the proof of Theorem~\ref{thm: all optimal mechanisms} establishes
\eqref{eq: optimal choice profit} at every such $\mu$.

At other posterior means, an optimal mechanism might violate both
\eqref{eq: optimal choice profit} and the price bound in Corollary
\ref{cor: prices for all bundles}. For example, if the principal
observes that the entire population chose the outside option over
a free unit of the only good, then $m^{*}=z^{*}=0$. Offering the
unit at any price $t\in(0,c(1))$ preserves optimality even though
$t<T(1)=c(1)$ and an agent with $\mu>t$ would purchase it at a loss
to the principal.

\paragraph{Separate selling}

The sufficiency argument for \eqref{eq: separate cost condition}
applies as stated. Conversely, suppose a separate mechanism is optimal.
Under $G^{*}$ the agent purchases $\xi z^{*}$ for almost every $\xi$.
Because $L_{ii}=1$ for $i\in J^{*}$, the one-good incentive comparisons
in the proof of Lemma \ref{Lemma: separate necessity} imply the same
component prices \eqref{eq: separate coordinate payment} on every
active good. The mechanism therefore contains $\Gamma^{\mathrm{sep}}(z^{*})$.
The posterior mean $\mu$ constructed in the proof of Lemma \ref{Lemma: separate necessity}
satisfies $\mu_{i}=0$ for $i\notin J^{*}$. For $i\in J^{*}$, the
first-order conditions yield $m_{i}^{*}=\partial_{i}K(z^{*})$, which
is positive by strict convexity and monotonicity of $K$. Accordingly,
\eqref{eq: optimal choice profit} holds at $\mu$ and implies \eqref{eq: separate cost condition}
as in Lemma \ref{Lemma: separate necessity}. If $J^{*}$ is empty,
\eqref{eq: separate cost condition} reduces to $c(0)=0$ and $\Gamma^{\mathrm{sep}}(z^{*})$
consists of the outside option.
\end{document}